\documentclass[aps,prx,10pt,twocolumn,amsmath,amssymb,superscriptaddress,notitlepage,floatfix]{revtex4-2}
\usepackage{graphics}
\usepackage{amsmath,bm}
\usepackage{dcolumn}
\usepackage{natbib}
\usepackage{epstopdf}
\usepackage{float}
\usepackage{graphicx}
\usepackage{epsfig}
\usepackage[pdfstartview=FitH]{hyperref}
\usepackage{color}
\usepackage{appendix}
\usepackage{ulem}

\newcommand{\rr}{{\bf r}}

\begin{document}
\title{Fractional Hall drag and counterpropagating edge modes in reverse-flux composite fermion states of lattice bosons}
\author{Tian-Sheng Zeng}
\affiliation{Entropy Function (Shenzhen) Technology Co., Ltd., Shenzhen 518000, China}
\date{\today}
\begin{abstract}
Composite fermion (CF) theories have successfully described a rich family of fractional quantum Hall states in continuum Landau levels, yet realizing multicomponent CF states on lattices at high band fillings remains challenging. Here we show that a chiral triangular lattice of hard-core bosons with shared onsite repulsion stabilizes the entire SU($N$) reverse-flux CF series at $\nu=N/(N-1)$ for $N=2, 3, 4$. While $N=2$ recovers the symmetry-protected bosonic integer quantum Hall benchmark, the $N>2$ states exhibit a striking reverse-flux transport signature: a negative diagonal Hall response accompanied by a positive fractional drag. Using exact diagonalization and density-matrix renormalization group calculations, we establish the topological order through quantized torus degeneracies, component-resolved Berry curvatures, and cylinder charge pumping. Furthermore, particle entanglement spectra reveal exact SU($N$) multiplet structures with momentum- and composition-resolved level counts matching those of projected CF trial states below common entanglement gaps, supported by substantial finite-size subspace fidelities. Real-space momentum-resolved entanglement spectra directly visualize the predicted $(1,N-1)$ counterpropagating edge structure and the predicted counting of mixed charge--neutral excitations. These results bridge continuum reverse-flux CF constructions and zero-external-field lattice models, establishing a programmable platform for multicomponent fractional topology.
\end{abstract}
\maketitle

\section{Introduction}

The composite fermion (CF) paradigm fundamentally reshaped our understanding of these strongly correlated fractional quantum Hall (FQH) liquids by mapping them into weakly interacting integer quantum Hall states of CFs~\cite{Laughlin1983,Jain1989}. Extending this profound framework to lattice systems without real external magnetic fields---known as fractional Chern insulators (FCIs)---promises to unlock controllable topological phases in quantum materials and synthetic platforms~\cite{Neupert2011,Sheng2011,RegnaultBernevig2011}. Optical and thermodynamic measurements provided evidence for
fractional Chern insulators in twisted MoTe$_2$~\cite{Cai2023MoTe2,Zeng2023MoTe2}. Electrical transport measurements resolved fractional anomalous Hall plateaus in twisted MoTe$_2$ and in rhombohedral graphene moir\'e superlattices~\cite{Park2023FQAH,Lu2024FQAH}. In a multicomponent system, however, a Hall measurement under a common drive probes the sum of component currents, so distinct quantum Hall liquids can share the same total Hall conductance while differing in how individual components carry current.

This distinction becomes particularly important in multicomponent quantum Hall systems, where internal degrees of freedom such as spin, valley, or layer support correlations that remain hidden in the total charge response~\cite{Halperin1983,Furukawa2013,
WuJain2013,Zeng2017,Zeng2018,Zeng2019}. Within CF theory, different ways of distributing composite fermions among these components can produce competing incompressible states at the same filling~\cite{Toke2006,Toke2007SU4,Balram2015}. Graphene provides a natural setting for exploring such multicomponent states~\cite{Dean2011,Feldman2012}. Layer-resolved transport in graphene double layers has revealed two-component CF states~\cite{Liu2019,Li2019} and provided evidence for fractional excitons~\cite{Zhang2025Nature}. More recently, a fractional Hall plateau at $\nu=5/7$ in GaAs triple quantum wells has provided evidence for correlations extending across three layers~\cite{Wang2026Trilayer}. These advances raise a fundamental question about the information accessible through Hall transport: can two quantum Hall liquids exhibit opposite signs of fractional Hall drag even when both their total Hall conductance and the net charge pumped by a component-selective flux are identical? For multicomponent quantum Hall liquids, a common drive couples only to the charge sector, whereas a component-selective drive also probes the neutral response associated with relative motion between components. The interplay of these charge and neutral responses determines the sign of fractional Hall drag. Understanding how these charge and neutral responses combine offers a microscopic basis for distinguishing competing topological states.

The \textit{reverse-flux} CF construction---in which attached statistical flux opposes the background flux in the continuum picture and reverses the effective field experienced by composite fermions---provides a natural setting for this question, yielding a particularly elegant and counterintuitive family of multicomponent states at $\nu = N/(N-1) > 1$. Their charge and neutral sectors have opposite chiralities, linking fractional Hall drag in the bulk to counterpropagating modes at the edge. While the \(N=2\) member is the symmetry-protected bosonic integer quantum Hall (BIQH) state with counterpropagating charge and spin modes~\cite{Senthil2013,Regnault2013,WuJain2013}, exploring the $N>2$ reverse-flux series is highly sought after for generating fractionalized quasiparticles and chiral $\mathrm{SU}(N)_1$ neutral currents~\cite{Wen1992a,Wen1995}. Although the forward-flux counterpart $\nu=N/(N+1)<1$ has been extensively studied in checkerboard and honeycomb Chern bands~\cite{Zeng2018,Zeng2024Three}, realizing the \textit{reverse-flux} sequence on a lattice has remained an open challenge. The fundamental obstacle is twofold: the system must avoid collapsing into trivial density waves at the high fillings $\nu>1$ required, and one must implement the intricate multicomponent mutual Chern--Simons correlations without relying on fine-tuned long-range interactions.

Addressing these challenges requires a deep understanding of how CFs behave inside a Chern band. Recent theoretical work has developed composite-fermion descriptions of fractional Chern insulators. In a CF mean-field approach, FCI stability is governed by a Hofstadter problem in an enlarged CF Hilbert space, with the trace condition emerging naturally as the flatness criterion~\cite{Hu2025PRL}. Methodologically, explicit CF trial wavefunctions for Chern bands have been developed via projection constructions, providing rigorous benchmarks~\cite{Hu2025PRB}. Furthermore, in rhombohedral graphene multilayers, a separate CF mean-field study finds that a reverse-flux condition (where the statistical flux opposes the conduction-band Berry curvature) can lead to widely separated CF Landau levels that are delocalized across layers~\cite{Ding2026}. However, these studies primarily focus on the conventional forward-flux Jain sequence or specific continuum/moiré realizations. These findings motivate the question of how a reversed effective field and the geometry of a Chern band together influence CF states in multicomponent lattice models. A further microscopic question arises in the hard-core limit. Since the onsite constraint can admix higher
Bloch bands, to what extent do the correlations of a continuum reverse-flux CF state survive in the lattice ground state?

Here, we overcome this impasse by demonstrating that a chiral triangular lattice provides the requisite frustrated geometry and band quantum geometry to stabilize the elusive reverse-flux series. The triangular lattice naturally suppresses simple two-sublattice density order~\cite{WesselTroyer2005}, while next-nearest-neighbor chiral hopping significantly narrows the lowest Chern band and makes its Berry curvature more uniform. This design simultaneously fulfills the requirements of Chern band flattening and density-wave suppression, motivated directly by the theoretical insights into CF stability in Chern bands. We demonstrate that under a shared hard-core constraint, this setup stabilizes the complete SU($N$)-singlet reverse-flux series in lattice boson systems at $\nu=N/(N-1)$ for $N=2,3,4$. At $\nu=3/2$, we find that the hard-core reverse-flux state and a previously proposed soft-core singlet~\cite{Zeng2024Three} share the same total Hall conductance yet exhibit opposite signs of fractional Hall drag. Remarkably, even the net particle transfer induced by a component-selective flux is identical in the two states. Their distinction resides in the neutral response, which determines how the transferred charge is redistributed among components.

Our analysis establishes a unified bulk-to-boundary characterization centered on two defining physical signatures: the fractional Hall drag response and the counterpropagating edge modes. Using exact diagonalization (ED) and density-matrix renormalization group (DMRG), we map out the low-energy spectra, and extract the component-resolved fractional drag through Berry curvatures and finite-cylinder charge pumping. Furthermore, we verify the bulk topological order by unambiguously confirming $\mathrm{SU}(N)$ multiplet structure of particle entanglement spectra (PES) and high wavefunction overlaps with projected reverse-flux CF trial states up to $N=4$, and directly visualize the $(1, N-1)$ counterpropagating edge modes and mixed charge--neutral excitation counting via real-space entanglement spectra. Together, these results bridge the longstanding gap between continuum theories and flat-band lattice realizations.

\section{Model and methods}\label{model}

To investigate the interplay between lattice frustration, band geometry, and strong interactions, we consider $N$ components of interacting hard-core bosons on a topological triangular lattice. The Hamiltonian reads
\begin{align}
H=&\sum_{\sigma}\sum_{(\rr,\rr')}
\left[t_1(\rr',\rr)b^\dagger_{\rr',\sigma}b_{\rr,\sigma} + t_2(\rr',\rr)b^\dagger_{\rr',\sigma}b_{\rr,\sigma}
+\mathrm{H.c.}\right]\nonumber\\
&+\frac U2\sum_{\rr}n_{\rr}(n_{\rr}-1),\quad
n_{\rr}=\sum_\sigma b^\dagger_{\rr,\sigma}b_{\rr,\sigma},
\label{tri}
\end{align}
where the pseudospin (flavor) is $\sigma=-(N-1)/2,\dots,+(N-1)/2$. The explicit complex phases in the nearest- and next-nearest-neighbor hoppings, $t_1(\rr',\rr)$ and $t_2(\rr',\rr)$, generate the synthetic gauge field that endows the lowest band with a non-trivial Chern number (see Appendix~\ref{band}). We fix the hopping amplitudes to $t_1=-t$ and $t_2=-t/4$, with a Peierls phase $\phi=\pi/3$ and energy unit $t=|t_1|=1$. Compared with $t_2=0$, the choice $t_2=-t/4$ narrows the lowest
band and reduces its Berry-curvature variation. We use this hopping ratio throughout the many-body calculations.

The hard-core constraint and particle-number conservation play distinct physical roles in our model. The hard-core limit ($U\to\infty$) is a purely local constraint that strictly forbids multiple occupancy on any single site, enforcing $n_{\rr} = \sum_\sigma b^\dagger_{\rr,\sigma}b_{\rr,\sigma} \leq 1$. Physically, this does not freeze the local charge; the site occupation can still coherently fluctuate between $0$ and $1$, which is essential for generating the many-body correlations.

Separately, because the Hamiltonian conserves the particle number of each individual flavor, the total Hilbert space fractures into disconnected sectors labeled by $N_\sigma = \sum_{\rr}b^\dagger_{\rr,\sigma}b_{\rr,\sigma}$. To facilitate the numerical simulation, we target the sector with a fixed set of $\{N_\sigma\}$ that corresponds to the desired band filling, with the total particle number $N_e = \sum_\sigma N_\sigma$ conserved. This global particle-number constraint is a numerical choice for targeting the ground state, whereas the local hard-core constraint defines the fundamental interaction physics.

The lattice contains $N_xN_y$ unit cells and $N_s=3N_xN_y$ sites. We define the band filling $\nu$ of the lowest Chern band and the site density $\bar{n}$ as:
\begin{equation}
\nu=\frac{N_e}{N_xN_y}, \qquad \bar{n}=\frac{N_e}{N_s}=\frac\nu3.
\end{equation}
For finite systems, we use exact diagonalization (ED) on tori of up to $N_s=18$ sites, labeling states by their center-of-mass momentum $K=(K_x,K_y)$. To access larger system sizes and directly probe edge physics, we employ density-matrix renormalization group (DMRG) on cylindrical geometries (open along $x$, periodic along $y$). Across all finite and infinite DMRG calculations, we retain bond dimensions up to $M=12200$.

\subsection{Role of the triangular lattice}\label{latticerole}

The reverse-flux series inherently demands higher band fillings $\nu=N/(N-1)$ than its forward-flux counterpart $\nu=N/(N+1)$. With the three-site unit cell used here, the site densities are $\bar{n}=1/2$ for $N=3$ and $4/9$ for $N=4$. Achieving such high fillings without triggering density-wave order is a major obstacle. The triangular geometry is deliberately chosen to frustrate the simplest two-sublattice density order instability. However, frustration alone is not a panacea: competing superfluids or supersolids can still emerge in related triangular-lattice models~\cite{WesselTroyer2005}, and nearest-neighbor repulsion can favor three-sublattice crystals~\cite{Zeng2022}. To isolate the topological physics, our Hamiltonian includes only onsite repulsion; this eliminates nearest-neighbor-driven crystalline orders, although it does not automatically preclude other competing phases.

Beyond real-space frustration, the specific chiral hopping pattern profoundly shapes the quantum geometry of the lowest Chern band, a property that can influence FCI stability~\cite{Roy2014}. At $t_2=-t/4$, the lowest band has Chern number $C=1$, bandwidth $W\simeq0.34t$, and an indirect gap $\Delta_{\mathrm{ind}}\simeq4.60t$, yielding a favorable gap-to-bandwidth ratio of $\sim13.6$. Crucially, changing $t_2$ from zero to $-t/4$ makes the Berry curvature much more uniform: its relative standard deviation $\delta_\Omega$ is suppressed from $0.437$ to $0.105$. This band flattening reduces the single-particle kinetic-energy scale, and the Berry curvature uniformization brings the band geometry closer to the Landau-level limit in this respect, which may favor fractional Chern insulating phases~\cite{ShavitOreg2024,Andrews2024Geometry}.

While the trace deviation $\delta_T$ also decreases (from $0.0304$ to $0.0218$), the determinant deviation $\delta_D$ increases slightly (from $0.00227$ to $0.00475$), reflecting the nontrivial trade-offs among quantum-geometric measures in this three-band model (see Appendix~\ref{qgeom} for a detailed characterization). Throughout the many-body calculations below, we fix $t_2 = -t/4$; a systematic scan over $t_2$ remains an interesting direction to track how the many-body gap evolves as the bandwidth and quantum geometry vary jointly. Together, the frustrated triangular lattice and favorable single-particle band geometry provide a well-controlled foundation for our many-body simulations. 

\section{Effective topological description}\label{theory}

We anchor the series at the known $N=2$ benchmark in this triangular lattice, where band filling $\nu=2$ yields a total density of $2/3$ boson per site~\cite{Zeng2022}. Previous numerical studies demonstrate a unique gapped ground state described by a quantized topological Chern number matrix $\mathbf{C}=\mathbf{K}^{-1}$, where
\begin{align}
\mathbf K=\begin{pmatrix}0&1\\1&0\end{pmatrix}.
\end{align}
The $\mathbf K$ matrix hosts two orthogonal eigenvectors $(1,1)/\sqrt{2}$ and $(1,-1)/\sqrt{2}$ with eigenvalues $+1$ and $-1$, generating one charged and one neutral edge mode with net chiral central charge $c_-=0$. Building upon this benchmark, we propose the general family for $N>2$:
\begin{align}
K_{ij}&=1-\delta_{ij}, &
(K^{-1})_{ij}&=\frac1{N-1}-\delta_{ij},\label{generalK}\\
|\det\mathbf K|&=N-1, &
\mathbf t^T\mathbf K^{-1}\mathbf t&=\frac{N}{N-1},
\end{align}
where $\mathbf t=(1,\ldots,1)^T$ is the charge vector. The matrix $\mathbf K$ has eigenvalue $N-1$ along
the charge direction and eigenvalue $-1$ in each of the $N-1$ orthogonal neutral directions.

The physical origin of fractional Hall drag becomes particularly transparent upon separating the charge and neutral sectors. Introducing the projectors $P_c=\mathbf t\mathbf t^T/N$ and $P_n=\mathbf I-P_c$, we obtain
\begin{equation}
\mathbf C=\mathbf K^{-1}
=\frac{1}{N-1}P_c-P_n.
\label{eq:charge-neutral-response}
\end{equation}
The charge response eigenvalue decreases as $1/(N-1)$, whereas all $N-1$ neutral channels retain a response
eigenvalue of $-1$, independent of $N$. A common flux couples exclusively to the charge sector,
yielding the total Hall response $\mathbf t^T\mathbf C\mathbf t=N/(N-1)$. By contrast, a component-selective flux probes both
the charge and neutral sectors.

The independence of the neutral response from $N$ has a simple microscopic origin. Flux attachment couples to the total density and therefore modifies only the charge sector. More generally, consider a reverse-flux CF state with one filled effective Landau level per component and $m$ attached vortices per particle. Its Abelian effective theory is characterized by
\begin{align}
\mathbf K_m &=m\mathbf t\mathbf t^T-\mathbf I =(mN-1)P_c-P_n, \label{eq:generalizedK}
\end{align}
where odd and even $m$ correspond to bosonic and fermionic particles, respectively. Consequently,
\begin{equation}
\mathbf C_m =\frac{1}{mN-1}P_c-P_n. \label{eq:generalizedresponse}
\end{equation}
For any neutral vector $\mathbf v_n$ satisfying $\mathbf t^T\mathbf v_n=0$, the flux-attachment term vanishes identically, giving
\begin{equation}
\mathbf C_m\mathbf v_n=-\mathbf v_n. \label{eq:neutraluniversality}
\end{equation}
Thus, within this family of reverse-flux states, the neutral response retains the chirality of the filled CF levels, independently of both the number of components and the number of attached vortices. The lattice bosons studied here correspond to $m=1$.

For one flux quantum threaded through component $s$, the corresponding unit vector $\mathbf e_s$ decomposes
as $\mathbf e_s=\mathbf t/N+(\mathbf e_s-\mathbf t/N)$. The resulting particle transfer is
\begin{align}
\Delta\mathbf N &=\mathbf C\mathbf e_s =\frac{\mathbf t}{N(N-1)} -\left(\mathbf e_s-\frac{\mathbf t}{N}\right) \nonumber\\
&=\frac{\mathbf t}{N-1}-\mathbf e_s.
\label{eq:selective-pumping}
\end{align}
The first and second terms in the second line represent the charge and neutral contributions, respectively. For $N=2$, these contributions cancel exactly in the driven component, recovering the purely off-diagonal BIQH response. For $N>2$, the
neutral contribution dominates in the driven component, producing a negative diagonal response $-(N-2)/(N-1)$ and a positive fractional drag $1/(N-1)$ in each undriven component.

The same charge--neutral decomposition governs the minimal edge theory. The signature $(1,N-1)$ of
$\mathbf K$ implies one charged U(1) mode counterpropagating against $N-1$ neutral modes. At an SU($N$)-symmetric edge fixed point, the neutral sector is described by the SU$(N)_1$ current algebra~\cite{Wen1992a,Wen1995}. We examine the resulting edge excitation counting in Sec.~\ref{edge}.

Focusing on $N=3$, the matrices take the form:
\begin{equation}
\mathbf K=\begin{pmatrix}0&1&1\\1&0&1\\1&1&0\end{pmatrix},\mathbf C=\mathbf K^{-1}=\frac12\begin{pmatrix}-1&1&1\\1&-1&1\\1&1&-1\end{pmatrix}.
\end{equation}
For SU(3), the first column of $\mathbf C$ gives $\Delta\mathbf N=(-1/2,1/2,1/2)$. Threading one flux quantum through the first
component transfers half a boson out of that component on the right half of the cylinder, while each undriven component gains half a boson. The net transfer is therefore $1/2$, compared with $3/2$ under a common flux insertion. These predictions can be tested directly through component-resolved charge pumping.

Beyond the drag response, the $\mathbf K$-matrix also dictates the fractional statistics of quasiparticles. For an integer quasiparticle vector $\mathbf l$, the charge (in units of the boson charge) is
\begin{equation}
Q_{\mathbf l}=\mathbf t^T\mathbf K^{-1}\mathbf l =\frac{\sum_\sigma l_\sigma}{N-1}. \label{qcharge}
\end{equation}
For $N>2$, a unit vector $\mathbf l=\mathbf e_\sigma$ carries the smallest nonzero fractional charge, $1/(N-1)$ modulo an integer. The vector $\mathbf t$ represents the combination of all $N$ unit vectors. At $N=2$, $|\det\mathbf K|=1$ leaves only the trivial anyon sector.

\subsection{Composite fermion and parton construction}\label{cftheory}
While the $\mathbf K$-matrix formalism provides a complete macroscopic description of the topological order and its edge structure, it does not immediately reveal the microscopic nature of the constituent particles. To uncover the physical origin of this series and rigorously confirm its topological nature, we bridge the macroscopic theory with the microscopic composite-fermion (CF) picture and its equivalent parton construction. On a lattice, flux attachment can be formulated using a Chern--Simons gauge theory~\cite{Sohal2018}. In the continuum flux-attachment picture~\cite{Jain1989}, binding one vortex to each boson changes its exchange statistics to fermionic. Let $\rho$ be the total particle density and $n_\phi>0$ the applied flux-quantum density. We take the attached statistical flux to subtract one quantum per particle, so the composite fermions see $n_\phi^{\rm CF}=n_\phi-\rho$. For $\nu=\rho/n_\phi>1$, this effective field is reversed. Filling one reverse-field Landau level for each of the $N$ physical components gives $\rho=N|n_\phi^{\rm CF}|$ and signed filling $\nu_{\rm CF}=-N$. The implied physical filling is
\begin{equation}
\nu=\frac{\nu_{\rm CF}}{1+\nu_{\rm CF}}=\frac{-N}{1-N}=\frac{N}{N-1}. \label{cffilling}
\end{equation}
Each flavor occupies a physical filling $\nu_\alpha=\nu/N=1/(N-1)$. With $\nu_{\rm CF}=+N$, the same relation yields the forward-flux filling $N/(N+1)$. Crucially, because this construction simply fills integer Landau levels of the composite fermions without invoking any pairing mechanisms (e.g., p-wave pairing), the resulting fractional quantum Hall states are strictly Abelian.

The reverse-field filling also naturally explains the singlet nature~\cite{WuJain2013,Geraedts2017}. Each orbital of the lowest effective Landau level is occupied by all $N$ flavors. Under a global rotation $U\in\mathrm{SU}(N)$, the product $\prod_{\alpha=1}^N f^\dagger_{m\alpha}$ of fermion creation operators in orbital $m$ acquires $\det U=1$. Filling every orbital this way gives a singlet, which is preserved by a flavor-independent projection.

Furthermore, this composite fermion state admits a mathematically equivalent fermionic parton representation~\cite{JainParton1989}, providing profound insights into its topological nature. Write the boson as $b_\alpha=f_\alpha d$, with the spinless parton $d$ filled at $\nu_d=1$ and the flavor partons $f_\alpha$ each filled at signed filling $-1$ in their common effective field. This decomposition has a local U(1) redundancy with opposite gauge charges for $f_\alpha$ and $d$. The gauge constraint matches the $d$ density to the total $f$ density. The two effective fluxes add to the physical flux, so $\nu^{-1}=\nu_d^{-1}+\nu_f^{-1}=1-1/N$, with $\nu_f=-N$.

A schematic continuum representative is
\begin{equation}
\Psi_{\mathrm{CF}}^{(N)}= \mathcal P_{\mathrm{LLL}}\!\left[ \Phi_{N_e}(\{z\}) \prod_{\sigma}\Phi_{N_e/N}(\{z_\sigma\})^* \right], \label{cftrial}
\end{equation}
where $N_\phi=N_e-N_e/N$ is the physical flux. The term $\Phi_{N_e}(\{z\})$ represents the Slater determinant of the spinless partons $d$ (analogous to the Jastrow factor $\prod_{i<j}(z_i-z_j)$ in conventional FQH wavefunctions), while the conjugated determinants $\Phi_{N_e/N}(\{z_\sigma\})^*$ distribute the $N$ flavors identically, thereby mathematically enforcing the exact SU($N$) singlet condition. $\mathcal P_{\mathrm{LLL}}$ projects the product to the lowest Landau level~\cite{Pu2017}. We map the projected continuum state to lattice orbitals in a fixed gauge, impose the shared onsite hard-core constraint, and normalize the resulting state~\cite{Wu2013Bloch}. Because the hard-core projection can mix lattice bands, we distinguish overlaps with the full ED states from overlaps within the lowest band. To test the trial wavefunctions against the lattice eigenstates, we compare their overlaps and symmetry-resolved particle entanglement spectra.


\begin{figure}[t]
\includegraphics[height=2.7in,width=3.35in]{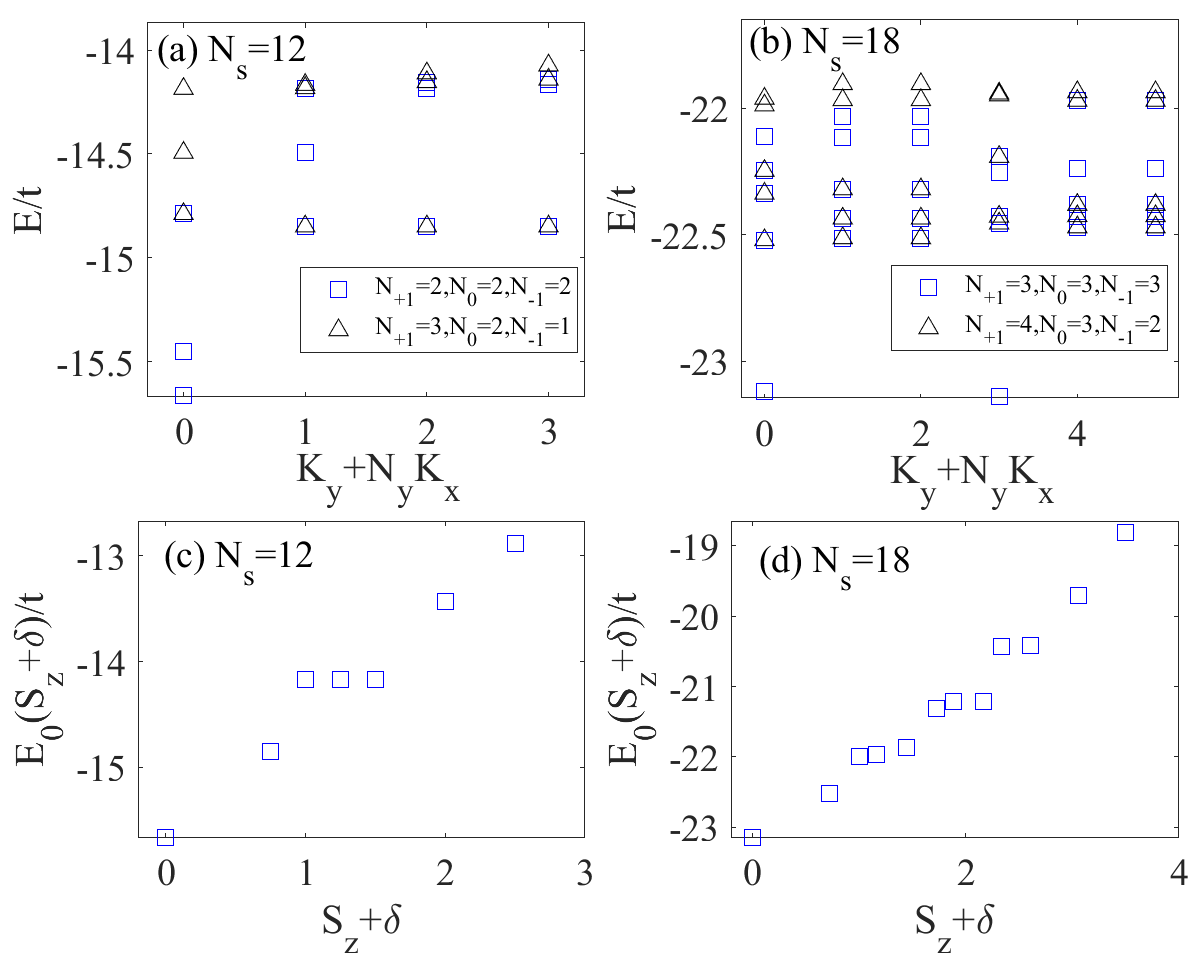}
\caption{\label{energy} Topological degeneracy at $\nu=3/2$ on triangular tori. (a),(b) Energy levels $E/t$ versus $K_y+N_yK_x$ for three-component hard-core bosons on $N_s=12$ and 18, respectively. Blue squares and black triangles denote the population sectors. (c),(d) Lowest energy $E_0/t$ in each sampled population sector versus $S_z+\delta$ for the corresponding sizes. The isolation of the two lowest levels in the balanced sector strongly suggests an SU(3) singlet doublet, characteristic of the reverse-flux CF state.}
\end{figure}

For two orthonormal sets of $q$-fold ED and CF states, the overlap matrix and mean subspace fidelity are defined as
\begin{equation}
O_{ab}=\langle\psi_a^{\mathrm{ED}}|\psi_b^{\mathrm{CF}}\rangle, \quad F=\frac{1}{q}\mathrm{Tr}(OO^\dagger)=\frac1q\sum_{a=1}^{q}s_a^2,
\label{subspaceF}
\end{equation}
where $s_a$ are the singular values of the overlap matrix. This comparison is invariant under independent changes of basis within either manifold.

\section{Three-component results at \texorpdfstring{$\nu=3/2$}{nu=3/2}}\label{Halperin}
\subsection{Topological degeneracy and SU(3) singlet ground states}

To identify the topological order at $\nu=3/2$, we first probe the ground-state degeneracy on finite periodic lattices. As shown in Figs.~\ref{energy}(a) and~\ref{energy}(b), a well-defined two-fold quasi-degenerate ground-state manifold emerges, separated from higher levels by a robust gap. This two-fold degeneracy perfectly matches the theoretical prediction from the determinant of the $\mathbf{K}$ matrix ($|\det \mathbf{K}|=2$).

Beyond mere degeneracy, the symmetry of the ground state provides a stringent test. By ordering the component populations as $N_{+1}\geq N_0\geq N_{-1}$ and mapping the lowest energy against the pseudospin polarization $S_z+\delta$ (here magnetization $S_z=\sum_{\sigma}\sigma N_{\sigma}/N$ and relative magnetization $\delta=(N_{+1}-N_0)/N_s$), we uncover a strong energetic preference for the balanced sector. As shown in Figs.~\ref{energy}(c) and~\ref{energy}(d), the lowest states reside exclusively at $S_z=\delta=0$ among all sampled populations, indicating that the system avoids any net pseudospin polarization.

\begin{figure}[t]
  \includegraphics[height=2.8in,width=3.4in]{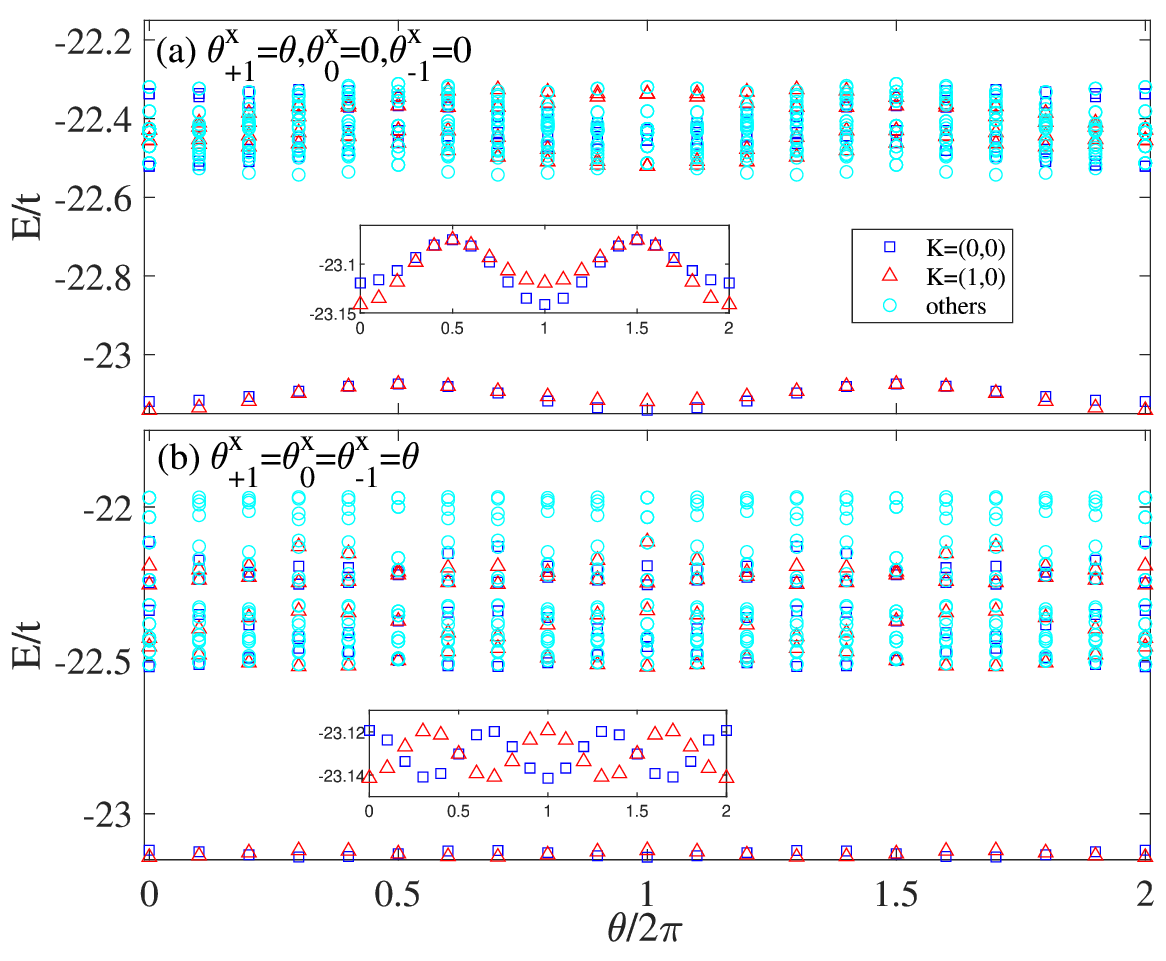}
  \caption{\label{flux} Low-energy spectra of three-component hard-core bosons on the $N_s=18$ torus under flux insertion along $x$. (a) $\theta_{+1}^x=\theta$, with $\theta_0^x=\theta_{-1}^x=0$. (b) $\theta_{+1}^x=\theta_0^x=\theta_{-1}^x=\theta$. The insets resolve the doublet at $K=(0,0)$ and $(1,0)$, whose two energies exchange after one flux quantum and return after two.}
\end{figure}

To rigorously confirm that these balanced states are true SU(3) singlets, we apply the six off-diagonal global generators of the SU(3) group, which mutually exchange particles among different components:
\begin{equation}
E_{\sigma,\sigma'}=\sum_{\rr}|\sigma\rangle_{\rr}\langle \sigma'|_{\rr},\qquad \sigma\ne\sigma'.
\end{equation}
Here $\rr$ denotes the lattice site, and the local operator $|\sigma\rangle_{\rr}\langle \sigma'|_{\rr}$ annihilates a boson with pseudospin $\sigma'$ and creates a boson with pseudospin $\sigma$. With the conventional fundamental Casimir $C_2=(N^2-1)/(2N)$, the quadratic Casimir operator is:
\begin{align}
\langle{\mathcal C}_2\rangle=&\frac{(N_{+1}-N_{-1})^2}{4} +\frac{(N_{+1}+N_{-1}-2N_0)^2}{12}\nonumber\\
&+\frac12\sum_{\sigma\ne\sigma'}\|E_{\sigma,\sigma'}|\psi\rangle\|^2. \label{casimir}
\end{align}
Remarkably, the Casimir expectations vanish to machine precision (e.g., $<10^{-20}$). This exact vanishing unambiguously establishes the SU(3)-singlet character of both degenerate states, ruling out any non-singlet admixture and confirming that the ground-state manifold is a pure topological doublet.

\subsection{Flux insertion and fractional Hall response}

\begin{figure}[t]
  \includegraphics[height=1.55in,width=3.4in]{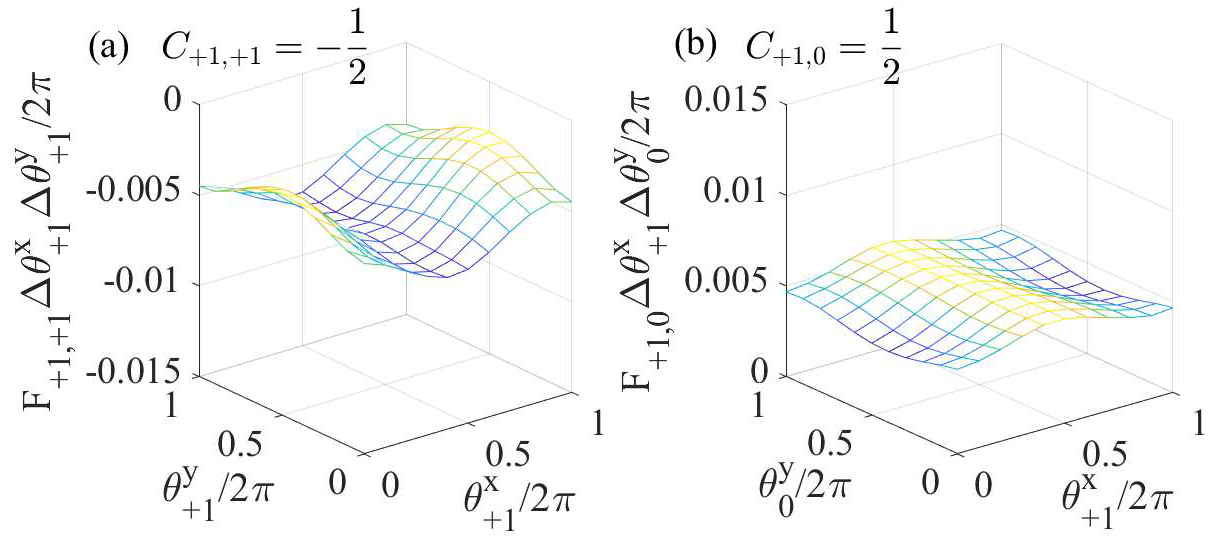}
  \caption{\label{berry} Fractional Hall response extracted from Berry phases. Plaquette Berry phases in units of $2\pi$ for the $K=(0,0)$ branch of the three-component doublet on the $N_s=18$ torus with $N_e=9$. The two twist angles are (a) $(\theta_{+1}^x,\theta_{+1}^y)$ and (b) $(\theta_{+1}^x,\theta_0^y)$, probing the diagonal and off-diagonal responses, respectively. The quantized sums ($-0.50$ and $0.50$) precisely match the fractional drag predicted by the $\mathbf K$-matrix.}
\end{figure}

The topological nature of this doublet is further revealed by its response to external magnetic flux. We simulate the insertion of a flux quantum by imposing twisted boundary conditions $\psi(\rr_{\sigma}+N_{\alpha})=\psi(\rr_{\sigma})\exp(i\theta_{\sigma}^{\alpha})$, where $\theta_{\sigma}^{\alpha}$ is the twist angle along $\alpha=x,y$. As shown in Fig.~\ref{flux}, these two-fold ground states evolve into each other without mixing with higher levels, and the system returns to itself upon the insertion of two flux quanta. This spectral flow is a spectral evidence for the twofold ground-state structure.

We next extract the component-resolved Hall response via Berry phases and cylinder charge pumping. For a locally smooth wavefunction $\psi$, we define its Berry curvature and its integral over the displayed twist domain as~\cite{Niu1985,Sheng2003} 
\begin{align}
C_{\sigma\sigma'}&=\frac{1}{2\pi}
\int_0^{2\pi}\!d\theta_\sigma^x\int_0^{2\pi}\!d\theta_{\sigma'}^y F_{\sigma\sigma'}, \label{chern}\\
  F_{\sigma\sigma'}&=\mathbf{Im}\left(\langle{\frac{\partial\psi}{\partial\theta_{\sigma}^x}}|{\frac{\partial\psi}{\partial\theta_{\sigma'}^y}}\rangle
-\langle{\frac{\partial\psi}{\partial\theta_{\sigma'}^y}}|{\frac{\partial\psi}{\partial\theta_{\sigma}^x}}\rangle\right).\nonumber
\end{align}
Using an $m\times m$ mesh Wilson loop ($m\geq10$) in Fig.~\ref{berry}, we obtain component-resolved Berry-phase sums of $-0.50$ and $0.50$ for the diagonal and off-diagonal responses, respectively, consistent with Eq.~\eqref{generalK}. 

\begin{figure}[t]
 \includegraphics[height=1.6in,width=3.4in]{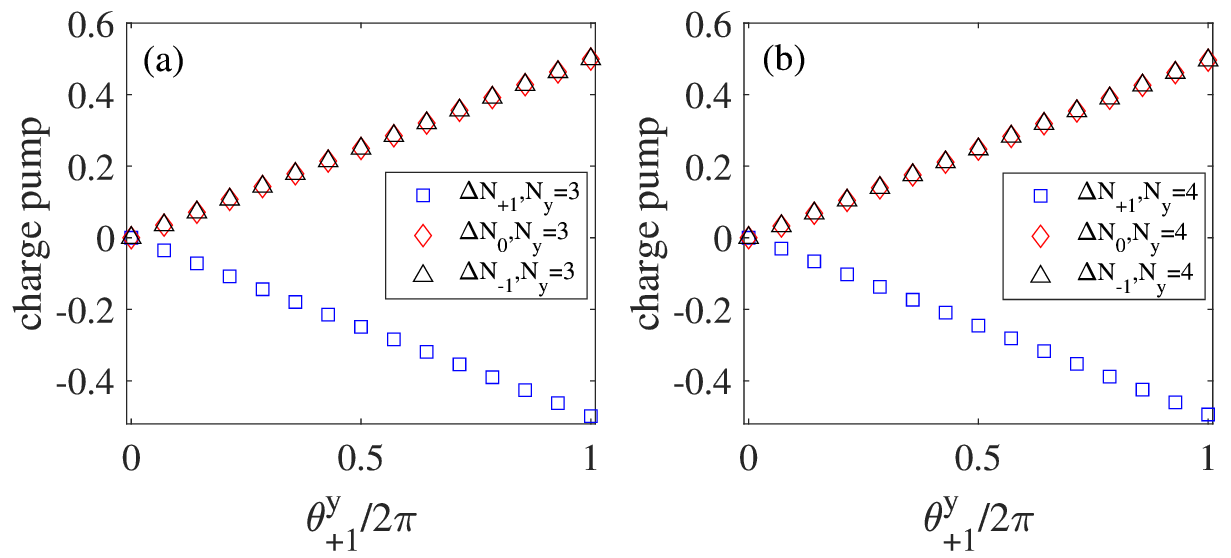}
 \caption{\label{pump} Quantized fractional charge pumping. Right-half charge transfers of three-component hard-core bosons at $\nu=3/2$ on finite triangular cylinders with widths (a) $N_y=3$ and (b) $N_y=4$. The twist is $\theta_{+1}^y=\theta$, with $\theta_0^y=\theta_{-1}^y=0$. The component-resolved transfers approach the theoretically predicted diagonal $-1/2$ and off-diagonal $1/2$ fractional drag responses.}
\end{figure}

\begin{figure*}[t]
\includegraphics[width=0.9\textwidth]{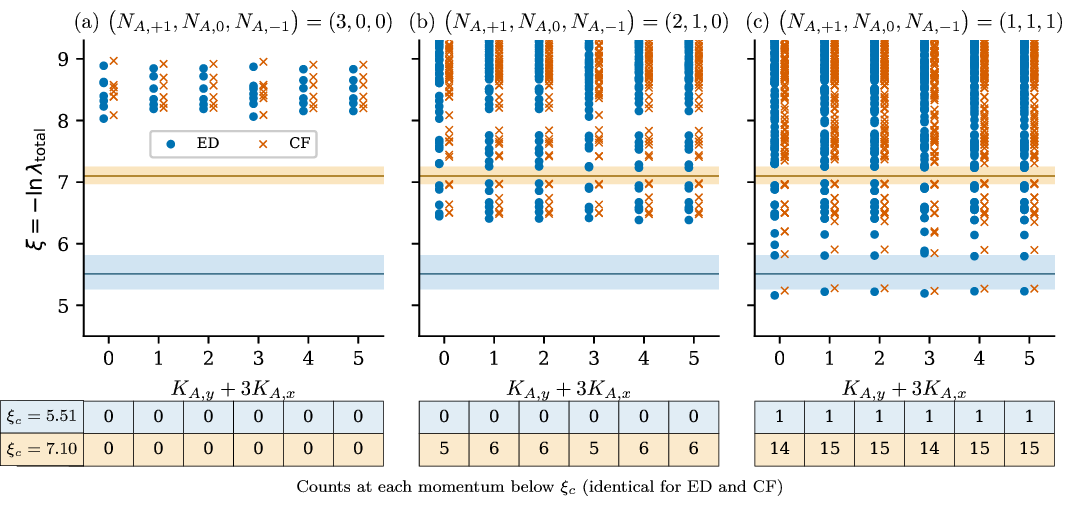}
\caption{\label{pesfig} SU(3) particle-entanglement comparison between the exact diagonalization (ED) and the mapped reverse-flux composite-fermion (CF) states with $N_A=3$. Panels resolve the representative component populations $(3,0,0)$, $(2,1,0)$, and $(1,1,1)$. All levels use $\xi=-\ln\lambda_{\rm total}$ with the full-density-matrix normalization in Eq.~\eqref{pesweight}. Shaded bands are intersections of the ED and CF gaps across all three compositions. The solid lines denote thresholds $\xi_c$, and the count rows below each panel show the identical level counts at every momentum for both the ED and CF states, highlighting the exact match of their multiplet structures.}
\end{figure*}

An independent and striking test of the Hall response is provided by charge pumping on a cylinder, a hallmark of the 2D quantum Hall effect~\cite{Laughlin1981}. We follow the evolution of the right-half charge $N_{\sigma}^{R}(\theta_{\sigma'}^{y})$ as a function of the twist $\theta_{\sigma'}^{y}=\theta$:
\begin{align}
N_\sigma^R(\theta)&=\sum_{\rr\in R}\langle n_{\rr,\sigma}\rangle_\theta,\nonumber\\
\Delta N_\sigma(\theta)&=N_\sigma^R(\theta)-N_\sigma^R(0),
\end{align}
where $R$ denotes the right half of the cylinder. As illustrated in Figs.~\ref{pump}(a) and~\ref{pump}(b), after one flux quantum, the transfers are:
\begin{align}
N_y=3:&\quad\Delta\mathbf N= (-0.4985,\ 0.4992,\ 0.4991),\nonumber\\
N_y=4:&\quad\Delta\mathbf N= (-0.4939,\ 0.4962,\ 0.4960). \label{pumpedvalues}
\end{align}
The negative diagonal transfer and positive fractional drag agree closely with Eq.~\eqref{eq:selective-pumping}. To resolve the charge and neutral contributions separately, we introduce two combinations of the component-resolved particle transfers,
\begin{align}
R_c&=\sum_{\sigma}\Delta N_\sigma, \nonumber\\
R_n&=\Delta N_s-\frac{1}{N-1}\sum_{\sigma\ne s}\Delta N_\sigma. \label{eq:charge-neutral-pump}
\end{align}
where $s$ denotes the driven component. The net transfer $R_c$ measures the charge response to this drive, while $R_n$ measures the motion of component $s$ relative to the other components. A common shift of all transfers cancels in $R_n$. Inverting Eq.~\eqref{eq:charge-neutral-pump} gives the mean drag per undriven component,
\begin{equation}
\overline{\Delta N}_{\rm u}\equiv\frac{1}{N-1}\sum_{\sigma\ne s}\Delta N_\sigma =\frac{R_c-R_n}{N}. \label{eq:mean-drag}
\end{equation}
The drag is positive when $R_n<R_c$ and negative when $R_n>R_c$. For the reverse-flux states, Eq.~\eqref{eq:selective-pumping} gives $R_c=1/(N-1)$ and $R_n=-1$.

For SU(3), the numerical transfers in Eq.~\eqref{pumpedvalues} yield
\begin{align}
N_y=3:\quad (R_c,R_n)&=(0.4998,-0.9977),
\nonumber\\
N_y=4:\quad (R_c,R_n)&=(0.4983,-0.9900). \label{eq:su3-neutral-pump}
\end{align}
Both cylinder widths yield $R_c\simeq1/2$ and $R_n\simeq-1$, consistent with the reverse-flux prediction. A particularly instructive comparison is provided by the soft-core SU(3) singlet proposed at the same filling in Ref.~\cite{Zeng2024Three}.
Under the same flux-insertion convention, this candidate exhibits $\Delta\mathbf N=(3/2,-1/2,-1/2)$.

The two candidates have identical total Hall conductance $\sigma_{xy}=3/2$ and identical net particle transfer $R_c=1/2$ under a component-selective drive. Their neutral responses, however, lie on opposite sides of $R_c$. Equation~\eqref{eq:mean-drag} gives
\begin{align}
\text{Hard-core:}\quad R_n&=-1,\qquad \overline{\Delta N}_{\rm u}=+1/2, \nonumber\\
\text{Soft-core:}\quad R_n&=+2,\qquad \overline{\Delta N}_{\rm u}=-1/2. \nonumber
\end{align}
The reversal of Hall drag thus exposes a difference in the neutral sector that is invisible to measurements of the total Hall conductance.

\subsection{Particle entanglement spectrum and SU(3) multiplets}\label{pes}

The particle entanglement spectrum (PES) provides a powerful probe of the bulk quasihole structure and topological correlations~\cite{Sterdyniak2011PES}. To enable a direct, absolute comparison across different composition sectors and against the trial wavefunctions, we restore the full statistical weight to the eigenvalues. In our numerical implementation, the reduced density matrix $\rho_A = \bigoplus_{\mathbf{n}} p_{\mathbf{n}}\tilde{\rho}_{A,\mathbf{n}}$ is block-diagonalized according to the subsystem composition $\mathbf{n}=(N_{A,+1},N_{A,0},N_{A,-1})$. Here $p_{\mathbf{n}}$ is the absolute probability of finding subsystem $A$ in composition $\mathbf{n}$, and $N_A=\sum_{\sigma}N_{A,\sigma}$. The matrix $\tilde{\rho}_{A,\mathbf{n}}$ is the normalized conditional density matrix within this specific sector, and its eigenvalues $\lambda_{\text{cond}}$ satisfy $\sum \lambda_{\text{cond}} = 1$. To map these to the common absolute scale, we rescale them by the sector's probability $p_{\mathbf{n}}$, yielding $\lambda_{\text{total}} = p_{\mathbf{n}} \lambda_{\text{cond}}$ and the shifted entanglement energies $\xi_{\text{total}} = \xi_{\text{cond}} - \ln p_{\mathbf{n}}$:
\begin{align}
p_{\mathbf n}&=\frac{\prod_{\sigma=1}^3\binom{3}{n_\sigma}}{\binom{9}{3}},\nonumber\\
\lambda_{\rm total}&=p_{\mathbf n}\lambda_{\rm cond},\qquad
\xi_{\rm total}=\xi_{\rm cond}-\ln p_{\mathbf n}.
\label{pesweight}
\end{align}
Using Eq.~\eqref{pesweight}, the probabilities for one representative composition sector of the $(3,0,0)$, $(2,1,0)$, and $(1,1,1)$ sectors are $1/84$, $9/84$, and $27/84$, respectively. Factoring in the color-permutation multiplicities of 3, 6, and 1 restores the unit total trace. Figure~\ref{pesfig} presents the resulting spectra on this common scale. 

Because the full-system ground states are SU(3) singlets, the full reduced density matrix remains invariant under global SU(3) rotations. The particle subsystem, however, can transform in a nontrivial representation, provided it combines with its complement to form an overall singlet. Since SU(3) rotations commute with translations, members of the same multiplet share identical momenta and degenerate entanglement energies. For $N_A = 3$ particles, the internal SU(3) degrees of freedom decompose into a symmetric decuplet, two mixed-symmetry octets, and an antisymmetric singlet: $\mathbf{3} \otimes \mathbf{3} \otimes \mathbf{3} = \mathbf{10} \oplus \mathbf{8} \oplus \mathbf{8} \oplus \mathbf{1}$.

This decomposition acts as a strict selection rule, dictating exactly how many levels each multiplet contributes to a given composition sector. At a fixed momentum and below a common threshold, let $m_{\mathbf{10}}$, $m_\mathbf{8}$, and $m_\mathbf{1}$ denote the numbers of decuplet, octet, and singlet multiplets. A decuplet contributes one level to each of the $(3,0,0)$, $(2,1,0)$, and $(1,1,1)$ sectors. An octet contributes one level to $(2,1,0)$ and two to $(1,1,1)$ (stemming from its two independent zero-weight states), whereas a singlet contributes one level only to $(1,1,1)$. This yields the linear relations:
\begin{align}
m_{\mathbf{10}}&=c_{3,0,0},\nonumber\\
m_\mathbf{8}&=c_{2,1,0}-c_{3,0,0},\nonumber\\
m_\mathbf{1}&=c_{1,1,1}-2c_{2,1,0}+c_{3,0,0}. \label{multiplets}
\end{align}
It is crucial to distinguish between the number of multiplets and the actual number of physical states. Each multiplet is an irreducible SU(3) representation containing $10$, $8$, or $1$ internal states. Our chosen sectors simply act as diagnostic windows to count the number of multiplets. Below $\xi_c=7.10$, the ED spectrum gives $(c_{3,0,0}, c_{2,1,0}, c_{1,1,1}) = (0, 34, 88)$. To reconstruct the true total number of SU(3)-symmetric levels in the particle entanglement spectrum, we weigh the multiplet counts by their internal degeneracies: $10m_{\mathbf{10}} + 8m_\mathbf{8} + m_\mathbf{1} = 34 \times 8 + 20 = 292$. The paired eigenvalues in the $(2,1,0)$ and $(1,1,1)$ sectors agree to within $2.55\times 10^{-15}$, confirming the exact SU(3) multiplet structure.

\subsection{Comparison with the SU(3) reverse-flux trial state}\label{cf3}
To directly test the microscopic validity of the reverse-flux CF construction, we compare the lattice ground states with the continuum trial wavefunctions. For the $2\times3$ torus with $N_e=9$, the projected trial state is $\mathcal P_{6}[\Phi_9\prod_{\sigma=1}^{3}\Phi_3^{\sigma *}]$. Details of the mapping are in Appendix~\ref{cf-torus}. 

We first quantify the full many-body overlap between the trial manifold and the exact lattice ground states. A singular-value decomposition of the overlap matrix yields:
\begin{align}
(s_1,s_2)=(0.9324,\ 0.9301),\quad F_{\mathrm{SU}(3)}=0.8672. \nonumber
\end{align}
The nearly equal and large singular values demonstrate that the trial state captures both degenerate directions of the ED doublet with high fidelity, establishing a strong microscopic correspondence.

\begin{figure}[b]
 \includegraphics[width=\linewidth]{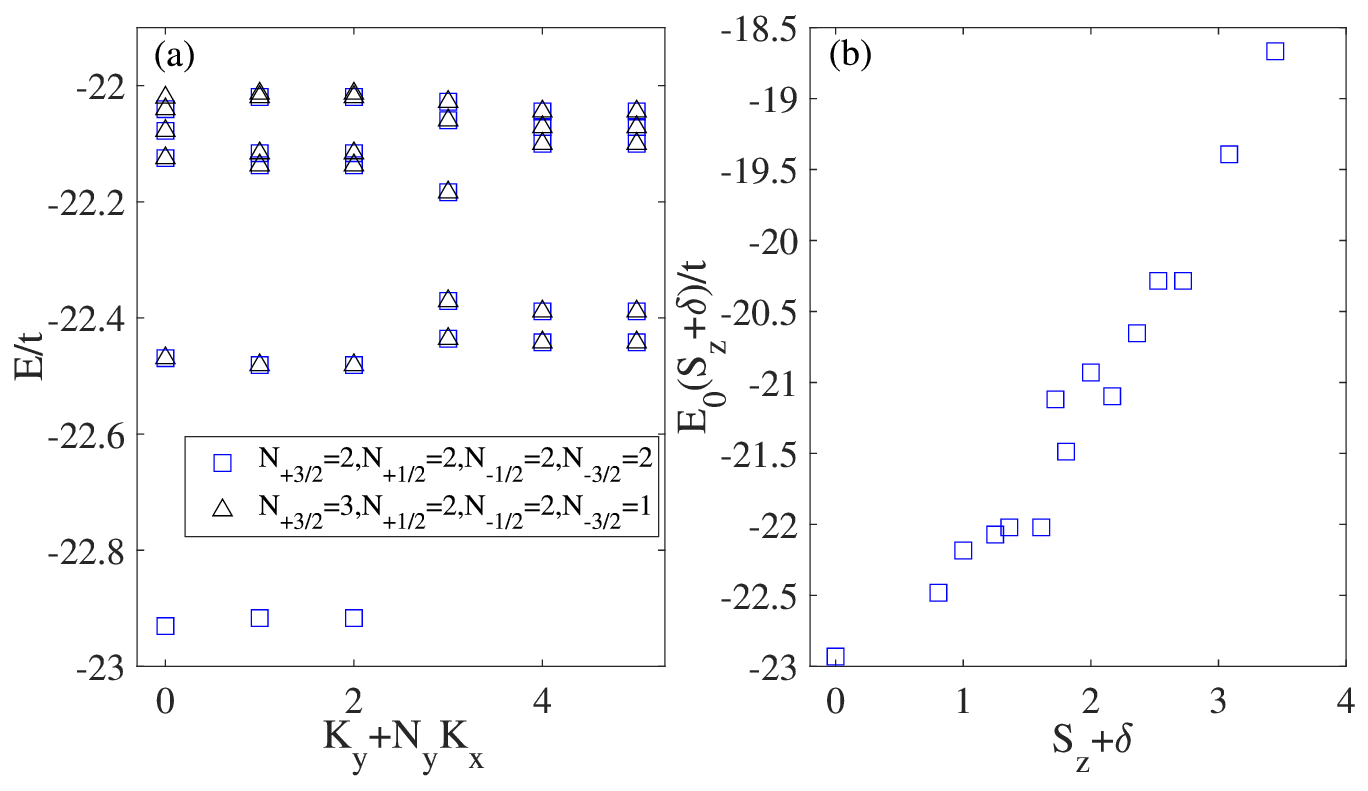}
 \caption{\label{energy4} ED results for eight four-component hard-core bosons at $\nu=4/3$ on the $N_s=18$ triangular torus. (a) Low-energy levels $E/t$ versus $K_y+N_yK_x$ for the balanced $(2,2,2,2)$ and imbalanced $(3,2,2,1)$ populations. (b) Lowest energy $E_0/t$ in each sampled population sector versus $S_z+\delta$. For these four-component data, $S_z=\sum_\sigma \sigma N_\sigma/N$ and $\delta=(N_{+3/2}-N_{+1/2})/N_s$.}
\end{figure}

While the global overlap is already high, a much more stringent structural test is provided by comparing the many-body entanglement spectrum. We analyze the PES of equal mixtures of the ED and trial states, using the same $N_A=3$ partition. At $\xi=7.10$, the CF trial state not only perfectly reproduces the ED total counts $(0, 34, 88)$, but also exactly matches the detailed momentum-resolved distributions, $(5,6,6,5,6,6)$ and $(14,15,15,14,15,15)$ for the $(2,1,0)$ and $(1,1,1)$ sectors, respectively. Furthermore, the energy scales are consistent: the CF trial gap $(6.98,7.31)$ has a width of $0.33$, comparable to the ED gap $(6.98,7.23)$ of width $0.25$. As shaded in Fig.~\ref{pesfig}, the intersections of the two gaps strictly overlap. Within this common energy window, the upper threshold identifies the exact same counts of 34 octets and 20 singlets in both reduced density matrices.

Together, these probes provide compelling evidence that the SU(3) reverse-flux CF state is the correct finite-size representative of the lattice ground state. Microscopically, the large wavefunction overlap demonstrates that the trial state captures the essential correlations of the true ground state. Spectroscopically, the PES counts below the common gap perfectly match the exact SU(3) multiplet structure. Macroscopically, the singlet character and the fractional drag response confirm the underlying topological order.

\begin{figure}[t]
  \includegraphics[width=\linewidth]{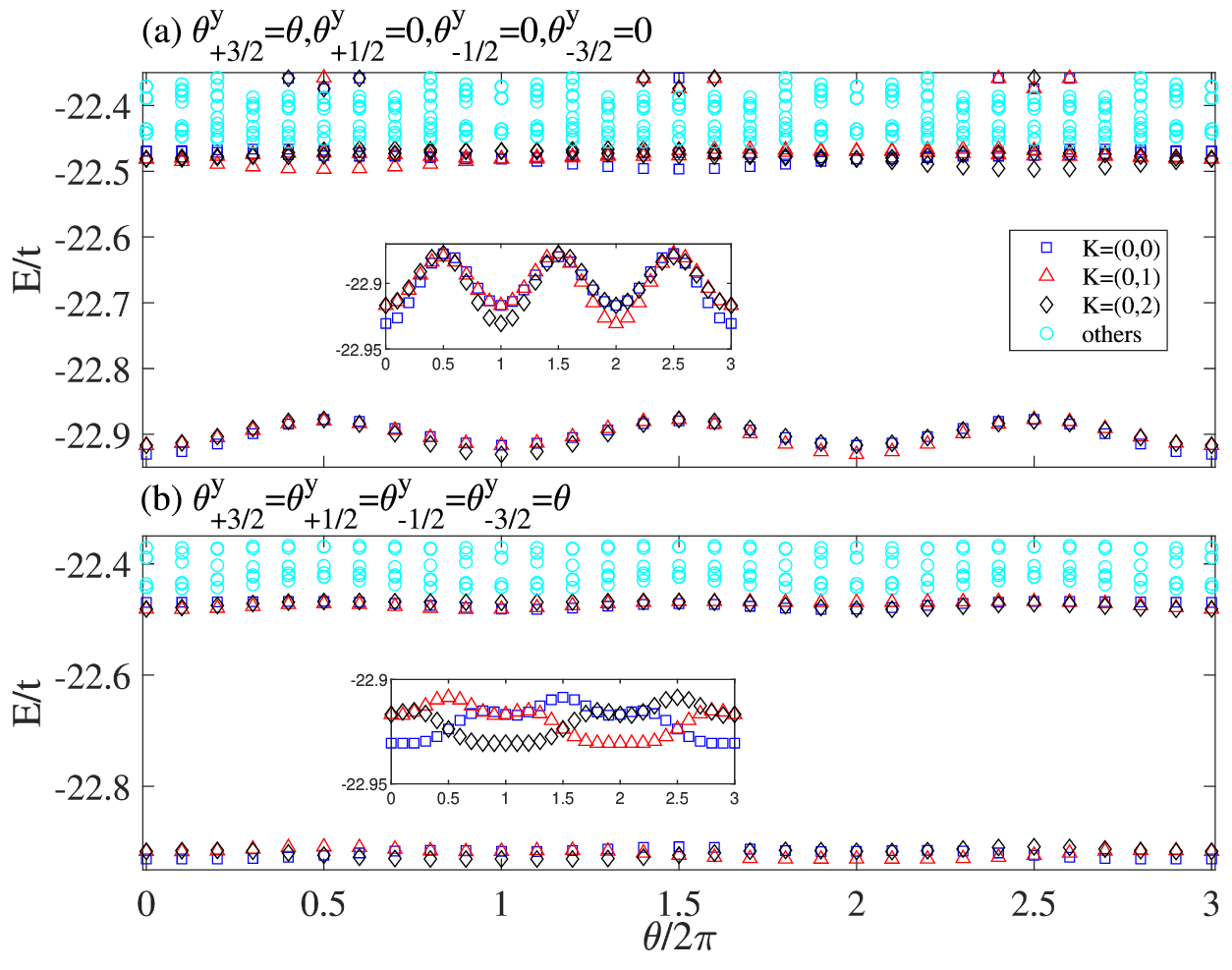}
  \caption{\label{flux4} Low-energy spectra of four-component hard-core bosons at $\nu=4/3$ on the $N_s=18$ torus under flux insertion along $y$. (a) $\theta_{+3/2}^y=\theta$ and all other twists vanish. (b) $\theta_{+3/2}^y=\theta_{+1/2}^y=\theta_{-1/2}^y=\theta_{-3/2}^y=\theta$. The insets resolve the triplet in $K=(0,0),(0,1),(0,2)$.}
\end{figure}

\section{Four-component results at \texorpdfstring{$\nu=4/3$}{nu=4/3}}\label{su4}

Increasing the number of components from three to four provides a further test of the reverse-flux mechanism. The predicted topological degeneracy increases from two to three, while the Hall drag decreases from $1/2$ to $1/3$. The neutral response, however, remains fixed at $-1$, as predicted by Eq.~\eqref{eq:charge-neutral-response}. We examine whether these distinct scaling properties emerge in the four-component lattice system at $\nu=4/3$.

Reverse-flux CF states have also been proposed for two-component bosonic spin singlets at this filling~\cite{WuJain2013}. Here we investigate the four-component SU(4) singlet, for which the effective theory predicts three independent neutral channels.

\subsection{Topological quantization}

At $\nu=4/3$ and finite system size ($N_e=8, N_s=18$), a well-defined low-lying manifold of three-fold quasi-degenerate ground states emerges, equally distributed across three momentum sectors, as shown in Fig.~\ref{energy4}(a). Crucially, this manifold exists strictly for the balanced component population $N_{+3/2}=N_{+1/2}=N_{-1/2}=N_{-3/2}=2$. By ordering the pseudospin populations and plotting the lowest energy as a function of polarization $S_z+\delta$ in Fig.~\ref{energy4}(b), we find the lowest states in the balanced sector among the populations sampled. To rigorously verify that each of the three low-energy states is an SU(4) singlet, we apply the twelve off-diagonal global generators of SU(4). The symmetry-resolved calculation yields a Casimir residual norm of $\|\mathcal{C}_2\psi\|<1.90\times10^{-15}$, in the symmetry-adapted representation, confirming the singlet character to machine precision.

Upon imposing twisted boundary conditions on the four-component bosons, the spectral flow of the triplet under flux insertion reveals the underlying topological structure, as shown in Fig.~\ref{flux4}. As the flux quanta thread different components, the three ground states coherently evolve into each other without mixing with higher levels, completing a cycle upon the insertion of three flux quanta. This spectral flow is consistent with the three-sector structure expected for the SU(4) reverse-flux candidate.

\begin{figure}[t]
  \includegraphics[height=1.82in,width=3.4in]{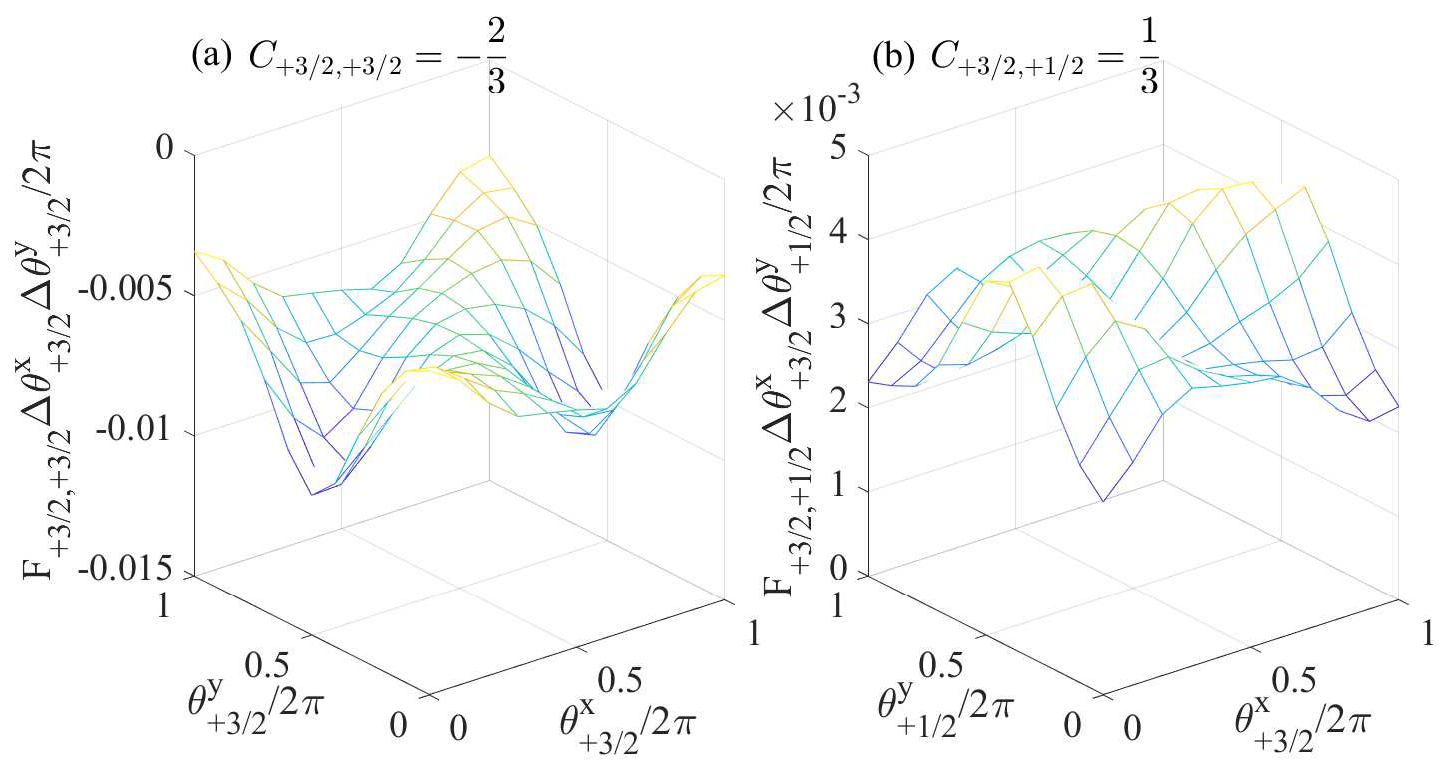}
  \caption{\label{berry4} Component-resolved Berry curvatures for the $K=(0,0)$ branch of the four-component triplet on the $N_s=18$ torus with $N_e=8$. The twist pairs are (a) $(\theta_{+3/2}^x,\theta_{+3/2}^y)$ and (b) $(\theta_{+3/2}^x,\theta_{+1/2}^y)$, probing the diagonal and off-diagonal responses, respectively.}
\end{figure}

Furthermore, the exact diagonalization allows us to extract the component-resolved Berry curvature for the $K=(0,0)$ ground state in Fig.~\ref{berry4}. We obtain:
\begin{equation*}
C_{+3/2,+3/2}=-0.6670, \quad C_{+3/2,+1/2}=0.3330.
\end{equation*}
These component-resolved values are in excellent agreement with the theoretically predicted $-2/3$ and $1/3$, with deviations of about $3.3\times10^{-4}$. Given the exact SU(4) permutation symmetry of the Hamiltonian, the off-diagonal elements are related by symmetry, and the full matrix structure is consistent with the fractional Hall response dictated by the inverse $\mathbf K$ matrix.

\begin{figure}[t]
 \includegraphics[width=\linewidth]{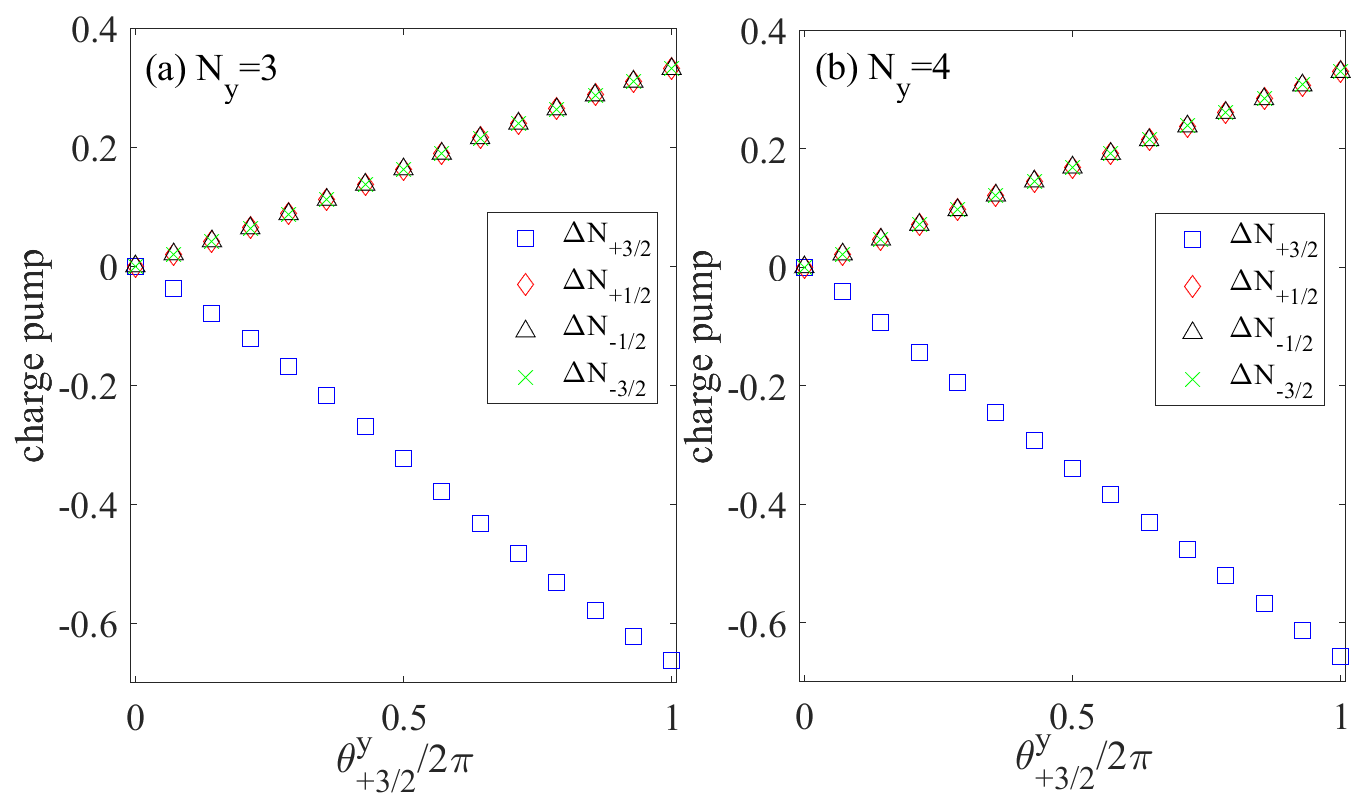}
 \caption{\label{pump4} Right-half charge transfers of four-component hard-core bosons at $\nu=4/3$ on finite triangular cylinders for widths (a) $N_y=3$ and (b) $N_y=4$. The twist is $\theta_{+3/2}^y=\theta$, with $\theta_{+1/2}^y=\theta_{-1/2}^y=\theta_{-3/2}^y=0$.}
\end{figure}

We further validate this component-resolved response on finite cylinders by threading a flux solely through the $+3/2$ component. In the right-half convention, Eq.~\eqref{eq:selective-pumping} predicts
\begin{equation}
\Delta\mathbf N = \mathbf C\mathbf e_{+3/2} = \left(-\frac{2}{3}, \frac13, \frac13, \frac13\right).
\end{equation}
For cylinder widths $N_y=3,4$ (with components ordered as $+3/2, +1/2, -1/2, -3/2$), we obtain right-half transfers at $2\pi$, as shown in Fig.~\ref{pump4}:
\begin{align}
N_y=3:\quad\Delta\mathbf N &=(-0.6628,\ 0.3320,\ 0.3312,\ 0.3312),\nonumber\\
N_y=4:\quad\Delta\mathbf N &=(-0.6571,\ 0.3296,\ 0.3294,\ 0.3299). \nonumber
\end{align}
The negative diagonal transfer and the three positive drag transfers agree with the predicted values
$-2/3$ and $1/3$, respectively, to within $0.01$ per component. Applying the charge--neutral decomposition in Eq.~\eqref{eq:charge-neutral-pump}, we obtain
\begin{align}
N_y=3:\quad (R_c,R_n)&=(0.3316,-0.9943),
\nonumber\\
N_y=4:\quad (R_c,R_n)&=(0.3318,-0.9867).
\label{eq:su4-neutral-pump}
\end{align}
Comparison with the SU(3) results in Eq.~\eqref{eq:su3-neutral-pump} reveals a common response structure. Increasing $N$ from three to four reduces the net particle transfer from approximately $1/2$ to $1/3$, while the neutral response remains close to $-1$ in both systems. The component-resolved pumping thus captures the distinct $N$ dependence of the charge and neutral sectors predicted by the reverse-flux theory.

Within the proposed Abelian $\mathbf K$-matrix description, the response matrix also determines the candidate quasiparticle statistics. The pumping calculation directly probes the bulk Hall response, while a determination of braiding statistics would require additional measurements.

\begin{figure*}[t]
\includegraphics[width=0.9\textwidth]{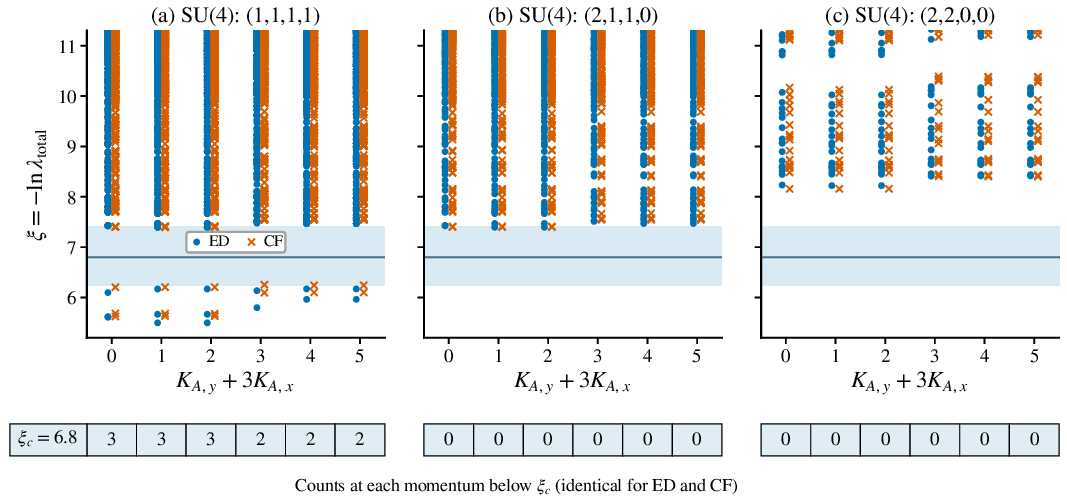}
\caption{\label{cf4pesfig} SU(4) particle-entanglement spectra of the ED and reverse-flux CF states, with $N_A=4$. Blue circles and orange crosses denote ED and CF, respectively. The panels show $(1,1,1,1)$, $(2,1,1,0)$, and $(2,2,0,0)$ in the component order $(+3/2,+1/2,-1/2,-3/2)$. All levels use $\xi=-\ln\lambda_{\rm total}$ and composition weights $(16,4,1)/70$. The shaded band is the common ED--CF gap, and the solid line marks $\xi_c=6.8$. The row below each panel gives the identical level counts at each momentum for both spectra.}
\end{figure*}

\subsection{Particle entanglement spectrum and SU(4) multiplets}\label{pes4}

To probe the bulk correlations of the four-component state, we analyze the particle entanglement spectrum (PES) of the equal mixture of the three ground states, tracing out $N_B=4$ of the eight particles. Because the total population of each flavor is fixed, the reduced density matrix is block-diagonal with respect to the subsystem compositions. We resolve the spectrum by momentum $(K_{A,x}, K_{A,y})$ and focus on three representative sectors: fully mixed $(1,1,1,1)$, partially polarized $(2,1,1,0)$, and paired $(2,2,0,0)$, as shown in Fig.~\ref{cf4pesfig}. The absolute probabilities of these composition blocks are:
\begin{align}
&p_{\mathbf n} = \frac{\prod_{\sigma=1}^{4}\binom{2}{n_\sigma}}{\binom{8}{4}},\nonumber\\
&(p_{1,1,1,1},p_{2,1,1,0},p_{2,2,0,0}) = \frac1{70}(16,4,1),\nonumber\\
&\lambda_{\rm total}=p_{\mathbf n}\lambda_{\rm cond}, \quad \xi_{\rm total}=\xi_{\rm cond}-\ln p_{\mathbf n}.
\label{su4pesweight}
\end{align}
Rescaling by these weights places all sectors—and the corresponding ED and trial spectra—onto a common absolute entanglement-energy scale.

Since the ground-state mixture is an SU(4) singlet, $\rho_A$ is SU(4)-invariant. The particle subsystem can nevertheless transform in a nontrivial representation, provided it combines with its complement to form a singlet. Each component contains exactly two particles in the full system, so a particle partition satisfies $N_{A,\sigma}\leq2$; this population bound is independent of the onsite hard-core constraint. SU(4) invariance then excludes any representation whose Young diagram has a first row longer than two boxes: its highest-weight state would require more than two particles of one component. The allowed irreducible representations are $\mathbf{1}$ ($[1,1,1,1]$), $\mathbf{15}$ ($[2,1,1]$), and $\mathbf{20}'$ ($[2,2]$), each of which may occur in multiple copies. In particular, the fully symmetric $\mathbf{35}$ and the mixed representation $[3,1]$ are excluded.

This selection rule enables a complete decoding of the multiplet structure using only the three representative sectors. A $\mathbf{20}'$ contributes $(2,1,1)$ levels to the $(1,1,1,1)$, $(2,1,1,0)$, and $(2,2,0,0)$ sectors; a $\mathbf{15}$ contributes $(3,1,0)$; and a singlet contributes $(1,0,0)$. At fixed momentum and below a threshold $\xi_c$, let $c_{\mathbf n}$ be the observed counts and $m_{\mathbf{20}'}$, $m_{\mathbf{15}}$, $m_\mathbf{1}$ be the multiplet numbers. This yields a triangular system of equations:
\begin{align}
m_{\mathbf{20}'}&=c_{2,2,0,0},\nonumber\\
m_{\mathbf{15}}&=c_{2,1,1,0}-c_{2,2,0,0},\nonumber\\
m_\mathbf{1}&=c_{1,1,1,1}-3c_{2,1,1,0}+c_{2,2,0,0}.
\label{su4multiplets}
\end{align}
Summing over all momenta, the ED spectrum at $\xi_c=6.8$ yields $(c_{1,1,1,1},c_{2,1,1,0},c_{2,2,0,0})=(15,0,0)$. This immediately tells us that the $(2,1,1,0)$ and $(2,2,0,0)$ filters are completely empty, meaning all 15 retained multiplets are pure singlets, in perfect agreement with the Casimir calculation. Their momentum-resolved counts are $(3,3,3,2,2,2)$.

For four bosons in an SU(4) singlet, the fully antisymmetric internal wavefunction requires a fully antisymmetric spatial wavefunction. Restricting the particles to six lowest-band orbitals would give a singlet space of dimension $\binom{6}{4}=15$.
The ED calculation retains all three bands. The six-orbital argument therefore accounts for a natural counting scale but does not explain why an entanglement gap isolates precisely these levels.
%

The emergence of an isolated 15-dimensional singlet manifold raises a microscopic question: can the reverse-flux CF wavefunctions reproduce both its momentum distribution and its separation from higher entanglement levels?

\subsection{Comparison with the SU(4) reverse-flux trial state}\label{cf4}

To rigorously test the microscopic nature of the $N=4$ ground state, we compare the ED triplet with the reverse-flux construction. For eight particles with two per component, the trial state is $\mathcal P_6[\Phi_8\prod_{\sigma=1}^{4}\Phi_2^{\sigma *}]$, with three center-of-mass sectors. After projecting to the lowest Landau level, mapping to lattice orbitals, and imposing the hard-core constraint, the mapped states are exact SU(4) singlets to machine precision ($\|\mathcal C_2\psi\|<2\times10^{-15}$).

The full microscopic overlap provides the first stringent test of this correspondence. The squared overlaps between the mapped trial states and the exact ED states are perfectly diagonal in momentum, yielding a high mean subspace fidelity $F=0.9050$ (Table~\ref{tab:lowestband}). Such a large overlap on a finite torus demonstrates that the reverse-flux wavefunction captures the dominant microscopic correlations of the lattice ground state.

To further verify that this similarity extends beyond simple wavefunction overlap, we turn to the particle entanglement spectrum (PES), which provides a more stringent structural test. At $\xi_c=6.8$, both the ED and mapped CF spectra yield identical low-energy counts $(15,0,0)$ and precisely the same momentum sequence $(3,3,3,2,2,2)$ in the fully mixed $(1,1,1,1)$ sector. The level-free intervals across the three compositions strongly overlap, with ED giving $(6.17,7.39)$ and the mapped CF state giving $(6.25,7.40)$. Their intersection is shaded in Fig.~\ref{cf4pesfig}. Strikingly, the 15 low-lying levels are confirmed to be SU(4) singlets in both spectra, highlighting that the trial state reproduces the identical low-energy level counts and quantum-number structure (momenta and SU(4) representations) of the lattice Hamiltonian.

\section{Composite fermion correlations in the lowest Chern band}\label{cfbands}
The substantial full-wavefunction fidelities obtained for SU(3) and SU(4) raise a further question. Do the
remaining discrepancies originate primarily from correlations within the lowest Chern band or from the microscopic treatment of higher-band configurations? Although the continuum CF states are initially mapped onto the lowest Chern band, imposing the onsite hard-core constraint admixes higher Bloch bands. To distinguish these contributions, we compare the exact and trial wavefunctions in complementary many-body band subspaces.

\begin{table}[t]
\caption{\label{tab:lowestband}
Many-body projection weights and momentum-resolved
fidelities of the ED ground states and reverse-flux
CF trial states on the $2\times3$ torus.
$w_{\rm ED}$ and $w_{\rm CF}$ denote the probabilities
that all particles occupy the lowest Chern band
in the exact and trial states, respectively.
$F$ is the squared overlap of the full lattice
wavefunctions, while $F_0$ and $F_Q$ are the squared
overlaps of their normalized projections onto the
lowest-band many-body subspace and its orthogonal
complement, respectively.
Bold entries highlight the lowest-band fidelities.
Mean values are obtained by averaging over the
ground-state momentum sectors.}
\begin{ruledtabular}
\begin{tabular}{ccccccc}
$N$ & $(K_x,K_y)$ & $w_{\rm ED}$ & $w_{\rm CF}$
& $F$ & $F_0$ & $F_Q$ \\
\hline
3 & $(0,0)$ & 0.2506 & 0.2816 & 0.8651
  & \textbf{0.9790} & 0.8269 \\
  & $(1,0)$ & 0.2518 & 0.2851 & 0.8693
  & \textbf{0.9857} & 0.8302 \\
  & Mean & 0.2512 & 0.2833 & 0.8672
  & \textbf{0.9824} & 0.8285 \\
\hline
4 & $(0,0)$ & 0.4315 & 0.4666 & 0.9047
  & \textbf{0.9837} & 0.8447 \\
  & $(0,1)$ & 0.4307 & 0.4663 & 0.9051
  & \textbf{0.9851} & 0.8446 \\
  & $(0,2)$ & 0.4307 & 0.4663 & 0.9051
  & \textbf{0.9851} & 0.8446 \\
  & Mean & 0.4310 & 0.4664 & 0.9050
  & \textbf{0.9846} & 0.8447 \\
\end{tabular}
\end{ruledtabular}
\end{table}

First, we calculate the particle occupancy of all components in different Bloch bands. On the $2\times3$ torus, the two upper bands accommodate $18.6\%$ and $12.9\%$ of the particles in the SU(3) and SU(4) ED ground states, respectively, compared with $19.8\%$ and $13.9\%$ in the corresponding CF trial states. The close agreement indicates that the hard-core projected CF states capture the overall magnitude of interband mixing.

To isolate the lowest-band correlations, we introduce the many-body projector
\begin{equation}
\mathcal{P}_0=\prod_{i=1}^{N_e}P_0^{(i)},\qquad
P_0=\sum_{\mathbf{k}}|\phi_{0\mathbf{k}}\rangle\langle\phi_{0\mathbf{k}}|, \label{eq:bandprojector}
\end{equation}
where $|\phi_{0\mathbf{k}}\rangle$ is a single-particle Bloch eigenstate of the lowest Chern band and $P_0^{(i)}$ acts on the orbital degrees of freedom of particle $i$, independently of its internal component. Since $\mathcal{P}_0$ and the onsite
hard-core projector $\mathcal{P}_{\rm hc}$ generally do not commute, we apply $\mathcal{P}_0$ to both hard-core lattice wavefunctions, which projects all $N_e$ particles onto the lowest Chern band. The corresponding many-body projection weights are
\begin{align}
w_{\rm ED}&=\langle\Psi_{\rm ED}|\mathcal{P}_0| \Psi_{\rm ED}\rangle, \nonumber\\
w_{\rm CF}&=\langle\Psi_{\rm CF}|\mathcal{P}_0| \Psi_{\rm CF}\rangle.
\label{eq:bandweight}
\end{align}
These quantities measure the probability that all $N_e$ particles simultaneously occupy the lowest Chern band in the exact and trial states, respectively.

As shown in Table~\ref{tab:lowestband}, averaging over the ground-state momentum sectors yields $(w_{\rm ED},w_{\rm CF})=(0.2512,0.2833)$ for SU(3) and $(0.4310,0.4664)$ for SU(4). Despite the predominant single-particle occupation of the lowest band, configurations involving at least one higher-band particle carry approximately $75\%$ and $57\%$ of the exact many-body ground-state weight for SU(3) and SU(4), respectively.

The weight $w_{\rm ED}$ sets an upper bound on the squared overlap with any normalized state $|\Phi_0\rangle$ confined to the lowest band in the same momentum sector. Since $\mathcal P_0|\Phi_0\rangle=|\Phi_0\rangle$,
\begin{align}
|\langle\Phi_0|\Psi_{\rm ED}\rangle|^2=|\langle\Phi_0|\mathcal P_0|\Psi_{\rm ED}\rangle|^2 \leq w_{\rm ED}.
\label{eq:singlebandbound}
\end{align}
The normalized projection of the ED state saturates this bound in the unrestricted lowest-band subspace. Averaging over momenta gives upper bounds of $0.2512$ and $0.4310$ for SU(3) and SU(4), respectively. The full CF fidelities, $0.8672$ and $0.9050$, exceed the respective bounds. Matching the full states this closely therefore requires higher-band amplitudes. This bound concerns microscopic wavefunction overlap and does not preclude a low-energy effective theory within one band.

We next compare the normalized lowest-band components of the two wavefunctions,
\begin{equation}
|\widetilde{\Psi}_X\rangle=\frac{\mathcal{P}_0|\Psi_X\rangle}{\sqrt{w_X}},\qquad X=\mathrm{ED},\mathrm{CF}, \label{eq:normalizedprojection}
\end{equation}
through their momentum-resolved fidelity
\begin{align}
F_0&=|\langle\widetilde{\Psi}_{\rm ED}|\widetilde{\Psi}_{\rm CF}\rangle|^2 \nonumber\\
&=\frac{|\langle\Psi_{\rm ED}|\mathcal{P}_0|\Psi_{\rm CF}\rangle|^2}{w_{\rm ED}w_{\rm CF}}. \label{eq:lowestbandF}
\end{align}

Remarkably, despite the substantial interband admixture, the mean lowest-band fidelity exceeds $98\%$ in both systems. Projection increases the mean fidelity from $0.8672$ to $0.9824$ for SU(3) and from $0.9050$ to $0.9846$ for SU(4).
The difference between the two mean fidelities decreases from $3.78$ to $0.23$ percentage points, revealing comparable accuracy of the reverse-flux CF description across the two fillings.

To determine how accurately the CF construction captures correlations involving higher bands, we consider the complementary subspace $\mathcal{Q}=1-\mathcal{P}_0$, which contains all configurations with at least one particle occupying a higher band.
The normalized fidelity within this subspace is
\begin{equation}
F_Q=\frac{|\langle\Psi_{\rm ED}|\mathcal{Q}|\Psi_{\rm CF}\rangle|^2}{(1-w_{\rm ED})(1-w_{\rm CF})}.\label{eq:higherbandF}
\end{equation}
The mean fidelities within this complementary subspace are $0.8285$ for SU(3) and $0.8447$ for SU(4). The corresponding infidelities, $1-F_Q$, are $17.15\%$ and $15.53\%$, respectively, approximately an order of magnitude larger than the lowest-band infidelities, $1-F_0$, of $1.76\%$ and $1.54\%$. This disparity persists across both fillings, indicating that the hard-core projected CF wavefunctions capture the overall magnitude of interband mixing more accurately than its detailed many-body structure.

The consistently high lowest-band fidelities across the two fillings demonstrate that the reverse-flux CF construction captures the dominant correlations within the lowest Chern band even when higher bands contribute substantially to the many-body ground states. These results identify the microscopic treatment of interband correlations as a key opportunity for improving lattice CF wavefunctions beyond the single-band description.

\section{Counterpropagating edge modes and charge--neutral excitations}\label{edge}

The component-resolved pumping results reveal a fractional charge response coexisting with a nearly unit negative neutral response for both SU(3) and SU(4). We now examine how this separation manifests itself in the edge excitation spectrum.

\begin{table}[t]
\setlength{\tabcolsep}{0.2cm}
\caption{\label{counting} Analytical edge-mode counting. The energy levels, relative momenta, and degeneracies of pure charge, pure neutral, and mixed excitations predicted by Eq.~\eqref{edgeham}.}
\begin{tabular}{c|c|c|c}
\hline
\hline
$H_{\rm edge}$ ($\frac{2\pi}{N_y}$) & $\Delta K_y$ ($\frac{2\pi}{N_y}$) & Modes & Degeneracy \\
\hline
0            &  $0$    &    -      &  1 \\
\hline
$v_c$        &  $1$    &  charge   &  1 \\
$v_n$        &  $-1$   &  neutral  &  2 \\
\hline
$2v_c$       &  $2$    &  charge   &  2 \\
$v_c+v_n$    &  $0$    &  mixed    &  2 \\
$2v_n$       &  $-2$   &  neutral  &  5 \\
\hline
$3v_c$       &  $3$    &  charge   &  3 \\
$2v_c+v_n$   &  $1$    &  mixed    &  4 \\
$v_c+2v_n$   &  $-1$   &  mixed    &  5 \\
$3v_n$       &  $-3$   &  neutral  &  10 \\
\hline
\end{tabular}
\end{table}

Since $\mathbf C=\mathbf K^{-1}$, the response matrix and the $\mathbf K$ matrix share the same eigenvectors and eigenvalue signs. The opposing signs of the charge and neutral responses therefore correspond, within the minimal edge theory, to counterpropagating charge and neutral modes~\cite{Wen1995}. For SU(3), the eigenvalues $(2,-1,-1)$ of $\mathbf K$ imply one charged mode propagating opposite to two neutral modes. This extends the charge and spin edge structure of the two-component BIQH state~\cite{Zeng2022}.

The simultaneous excitation of oppositely propagating branches gives rise to mixed charge--neutral levels. Their momentum-resolved multiplicities provide a quantitative test of the edge theory beyond the counting of individual branches. We investigate these excitations using the real-space entanglement spectrum (ES) of the SU(3) state.

By diagonalizing the three-component Lagrangian in the effective field theory, the edge Hamiltonian and momentum operators (apart from a constant shift) take the form:
\begin{align}
H_{\rm edge}&=\frac{2\pi}{N_y}
\left(v_c L_c+v_1 L_1+v_2 L_2\right),\nonumber\\
\Delta K_y&=\frac{2\pi}{N_y}(L_c-L_1-L_2),\nonumber\\
L_a&=\sum_{m\geq1}^{\infty}m\, n_m^a,\quad a=c,1,2,
\label{edgeham}
\end{align}
Here $v_c,v_1,v_2>0$ are mode velocities, with $v_1\simeq v_2\equiv v_n$ in the neutral basis, and $n_m^a$ are non-negative oscillator occupation numbers. This opposing dispersion directly visualizes the counterpropagating nature of the edge modes. We can thus classify the edge excitations into three categories: (i) purely charged modes ($L_c>0, L_1+L_2=0$), (ii) purely neutral modes ($L_c=0, L_1+L_2>0$), and (iii) mixed charge-neutral modes ($L_c>0,L_1+L_2>0$).

By enumerating the degenerate level pattern of $\{n_m^c,n_m^1,n_m^2\}$ for any momentum $\Delta K_y$, we obtain the low-energy degeneracies of each edge mode, as summarized in Table~\ref{counting}. The counting sequences, notably the $1,1,2$ for the charged branch, the $1,2,5$ for the neutral branches, and the $(5,2,4)$ for the mixed modes, serve as strict theoretical fingerprints to be tested against numerics.

\begin{figure*}[t]
 \includegraphics[width=0.95\textwidth]{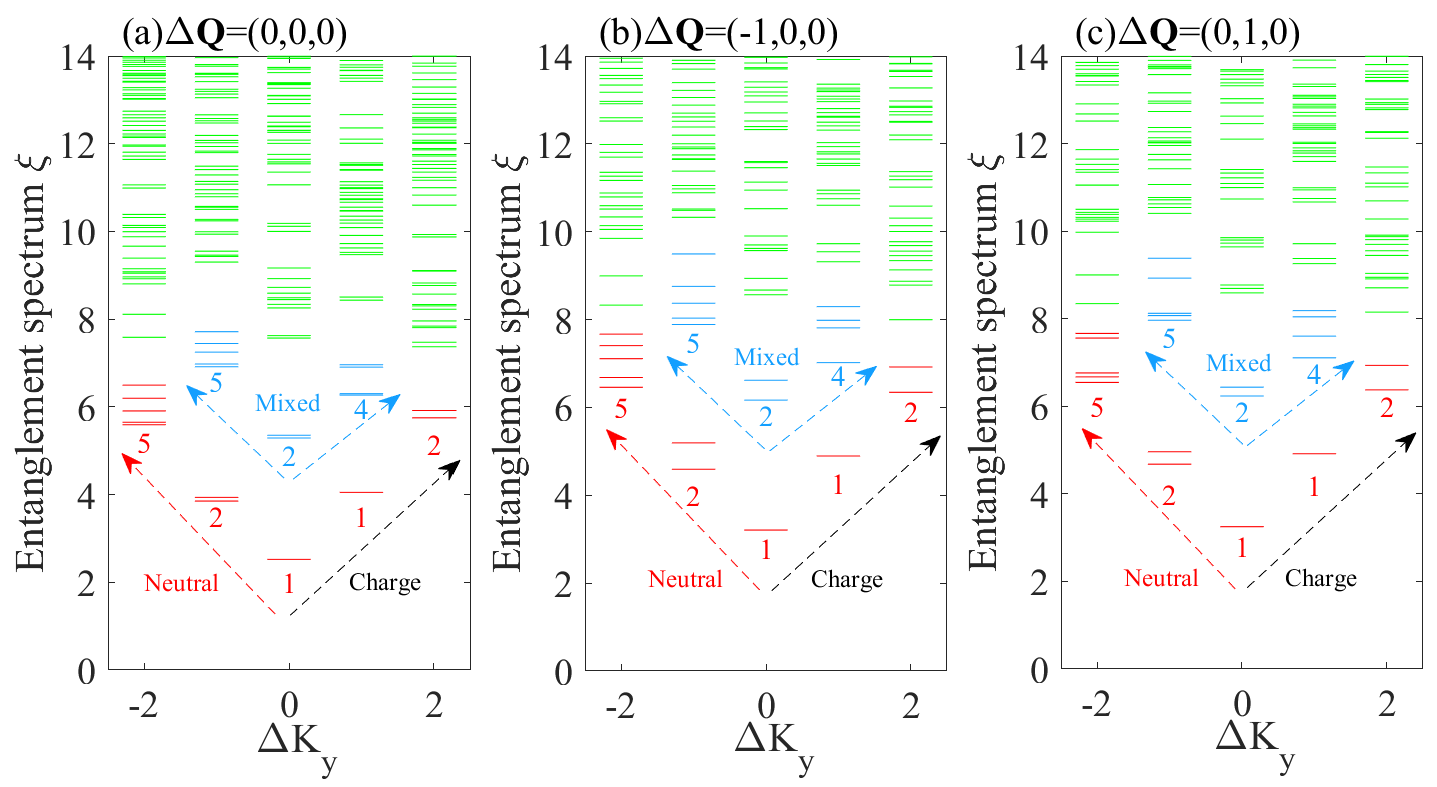}
 \caption{\label{es} Counterpropagating edge modes resolved by the momentum-resolved entanglement spectrum. Results for three-component hard-core bosons at $\nu=3/2$ on the infinite triangular cylinder with $N_y=5$ and bond dimension $M=12200$. The component-charge sectors are (a) $\Delta\mathbf Q=(0,0,0)$, (b) $\Delta\mathbf Q=(-1,0,0)$, and (c) $\Delta\mathbf Q=(0,1,0)$. The horizontal axis shows the relative momentum $\Delta K_y=K_y-K_{y}^{0}$ (in units of $2\pi/N_y$). The rightward black arrow denotes the charged branch with counts $1,1,2$, and the leftward red arrow denotes the two neutral branches with counts $1,2,5$. Blue bars mark the mixed charge--neutral $(5,2,4)$ patterns at $\Delta K_y=-1,0,+1$, respectively.}
\end{figure*}

Numerically, we probe this edge structure via DMRG calculations on an infinite cylinder divided into left and right halves along the $x$-direction. The entanglement spectrum is defined as $\xi_i=-\ln\rho_i$, where $\rho_i$ is the eigenvalue of the right-half reduced density matrix $\widehat{\rho}_R$, which reveals the characteristic chirality of the edge modes~\cite{Li2008,Sterdyniak2012RSES}. In Figs.~\ref{es}(a-c), we plot the momentum-resolved ES for width $N_y=5$. Remarkably, our numerical spectrum perfectly reproduces the analytical counting patterns: (i) the sequence $1,1,2$ at $\Delta K_y=(0,1,2)$ for the forward-moving charged mode; (ii) the sequence $1,2,5$ at $\Delta K_y=(0,-1,-2)$ for the backward-moving neutral modes; and (iii) the sequence $(5,2,4)$ at $\Delta K_y=(-1,0,+1)$ for the mixed charge-neutral modes.

Furthermore, we verify the decoupling of edge modes via energy additivity. If the charged and neutral parts of the entanglement Hamiltonian are additive, the mixed excitation energy follows:
\begin{equation}
\xi_{\rm add}=\xi_c^{\rm pure}+\xi_n^{\rm pure}-\xi_0,
\end{equation}
where $\xi_0$ is the lowest level of the same charge sector. For the lowest two levels of mixed modes at $\Delta K_y=0$, the numerical and additive pairs closely match:
\begin{equation*}
\begin{array}{c@{\qquad}c@{\qquad}c}
\Delta{\mathbf Q} & \text{Numerical} & \text{Additive}\\
(0,0,0)   & (5.289,\,5.352) & (5.378,\,5.462)\\
(-1,0,0)  & (6.165,\,6.619) & (6.277,\,6.878)\\
(0,1,0)   & (6.235,\,6.436) & (6.344,\,6.628)
\end{array}
\end{equation*}
The remarkable agreement between the numerical data and the additive prediction confirms that the charged and neutral edge modes are largely decoupled and propagate independently. This $(5,2,4)$ counting profile thus provides a distinctive fingerprint of the SU(3) chiral edge structure, beautifully complementing the bulk topological invariants.

Extending the edge-mode counting approach used for two-component bosonic quantum Hall states~\cite{Geraedts2017}, we derive the mixed-mode multiplicities for general SU($N$). For a system with one charged branch and $(N-1)$ neutral branches, the generating functions for fixed zero modes are
\begin{equation*}
Z_{\rm c}(x)=\prod_{m\ge1}\frac{1}{1-x^m}, Z_{\rm n}(x)=\prod_{m\ge1}\frac{1}{(1-x^m)^{(N-1)}}.
\end{equation*}
By expanding these generating functions into a power series, one can directly read off the degeneracies: the coefficient of $x^{L_c}$ counts the number of microscopic charged-mode configurations for a given $L_c$, while the coefficient of $x^{L_n}$ counts the neutral-mode configurations at a total oscillator level $L_n = \sum_{a=1}^{N-1} L_a$.

A mixed charge-neutral excitation corresponds to simultaneously populating both types of modes. For the lowest mixed excitations with oscillator occupations $(L_c, L_n) = (1,2)$, $(1,1)$, and $(2,1)$, which correspond to relative momenta $\Delta K_y = (-1, 0, +1)$, the degeneracy counts are analytically given by
\begin{equation}
\left(\frac{(N-1)(N+2)}{2},\; N-1,\; 2(N-1) \right).
\end{equation}
The resulting multiplicities are $(5,2,4)$ for SU(3) and $(9,3,6)$ for SU(4). The former are consistent with the low-lying entanglement levels in Fig.~\ref{es}, while the latter provide a prediction for future numerical studies. The dependence on $N$ highlights a distinction between bulk transport and edge spectroscopy. Each neutral channel carries the same response eigenvalue of $-1$, whereas the number of independent neutral branches grows with $N$. Mixed-mode counting is sensitive to this growing multiplicity of neutral degrees of freedom.

\section{Discussion and outlook}\label{summary}

We have investigated multicomponent hard-core bosons on a chiral triangular lattice at $\nu=N/(N-1)$ using exact diagonalization and density-matrix renormalization group. By combining the frustrated triangular geometry with chiral hopping that flattens the Chern band, we circumvented the competing density-wave orders that typically plague high band fillings, and demonstrated the lattice realization of the Abelian SU($N$)-singlet reverse-flux quantum Hall series. Our systematic probes---including torus degeneracy, component-resolved charge pumping, and chiral edge spectra---provide a self-consistent fingerprint of the $\mathbf{K}$-matrix predicted by the reverse-flux composite-fermion construction. In addition, the particle entanglement spectra reproduce the momentum- and composition-resolved level counts of the projected CF trial states below selected common gaps, and the corresponding ground-state subspaces have substantial finite-size fidelities.

The defining physical hallmarks of these lattice boson states are the fractional Hall drag and the counterpropagating edge modes. Driving one component induces a negative diagonal response but a positive drag on the other $N-1$ components. This bulk response can be directly quantified: threading one flux quantum for a single component reduces its mean particle number in the right half of the cylinder, while each undriven component gains approximately half a boson in the SU(3) state and one third of a boson in the SU(4) state. More generally, the reverse-flux CF series exhibits an $N$-dependent fractional charge response together with an $N$-independent neutral response eigenvalue of $-1$. The same charge--neutral structure underlies the counterpropagating edge modes. For SU(3), the observed $(5,2,4)$ counting of mixed charge--neutral excitations is consistent with one charged mode propagating opposite to two neutral modes. The predicted $(9,3,6)$ sequence for SU(4) reflects the additional neutral branch. Together, fractional Hall drag and edge entanglement spectroscopy provide complementary probes of the charge and neutral sectors of multicomponent topological liquids.

An important open question concerns how quantum geometry influences the stability of reverse-flux CF states. Although our many-body calculations focus on $t_2=-t/4$, the bandwidth, Berry-curvature fluctuations, and deviation from the ideal trace condition attain their minima at distinct hopping parameters (Table~\ref{geomopt}). This separation provides a setting for investigating how band geometry and the reversed effective field jointly shape the CF quasiparticle dispersion and many-body gap, a question motivated by recent advances in CF theories of Chern bands~\cite{Hu2025PRL,Hu2025PRB,Pu2026,Ding2026}. It would also be interesting to explore whether suitable interactions favor paired or clustered descendants of these states, building on previous studies of negative-flux non-Abelian states~\cite{Jolicoeur2007Negative} and CF pairing~\cite{Moller2008Pair,Shi2026}.

More broadly, our results shed light on how continuum CF correlations survive in multiband lattice systems. Despite substantial interband mixing, the normalized lowest-band components of the exact and trial states exhibit mean fidelities exceeding $98\%$ for both SU(3) and SU(4), whereas the infidelity is an order of magnitude larger in configurations involving higher bands.
This disparity indicates that the reverse-flux CF construction accurately captures correlations within the lowest Chern band, while larger discrepancies persist in configurations involving higher bands. The band-resolved fidelities obtained here identify the microscopic description of interband correlations as a key challenge for multiband CF theory. Ultimately, a multiband theory of composite fermions may clarify how universal fractional quantum Hall correlations emerge from the interplay of band geometry, interband mixing, and strong local interactions.

\begin{acknowledgments}
T.S.Z. thanks D. N. Sheng and W. Zhu for inspiring discussions and prior collaborations on multicomponent fractional quantum Hall physics in topological flat-band models. The author also acknowledges the \href{https://www.entropec.com}{Entropec quantum-computing platform} for computational resources and support for this work. 
\end{acknowledgments}

\appendix
\section{Hopping parameters and quantum geometry}\label{band}

In this section, we provide the explicit parameters of our model. Table~\ref{bonds} specifies the zero-twist hopping parameters. Let $\mathbf a_1=(1,0)$ and $\mathbf a_2=(1/2,\sqrt3/2)$, with the intracell orbital positions $\mathbf r_A=0$, $\mathbf r_B=(2\mathbf a_1-\mathbf a_2)/3$, and $\mathbf r_C=(\mathbf a_1+\mathbf a_2)/3$. An entry $(\alpha,\beta;d_1,d_2;T)$ contributes $T b^\dagger_{\mathbf R+d_1\mathbf a_1+d_2\mathbf a_2,\beta,\sigma}b_{\mathbf R,\alpha,\sigma}+\mathrm{H.c.}$ for every unit cell and component. All directed bonds are counted exactly once. As in the numerical model, the nearest-neighbor amplitudes contain phases $2\phi$, and the same-sublattice next-nearest-neighbor amplitudes contain phases $\phi$. The explicit signs are physically crucial, as $t_1$ and $t_2$ are negative in our calculations.

\begin{table}[t]
\caption{\label{bonds}\textbf{Directed bonds in Eq.~\eqref{tri}.} Each listed displacement in a multi-entry row denotes a separate bond with the same amplitude.}
\begin{ruledtabular}
\begin{tabular}{ccc}
$(\alpha,\beta)$ & $(d_1,d_2)$ & $T$\\
$(A,C)$ & $(0,0)$ & $-t_1e^{2i\phi}$\\
$(C,B)$ & $(0,0)$ & $t_1e^{2i\phi}$\\
$(B,A)$ & $(0,0)$ & $t_1$\\
$(A,B)$ & $(-1,1)$ & $t_1$\\
$(B,C)$ & $(0,-1)$ & $t_1e^{2i\phi}$\\
$(C,A)$ & $(1,0)$ & $-t_1$\\
$(A,B)$ & $(-1,0)$ & $t_1$\\
$(B,C)$ & $(1,-1)$ & $t_1$\\
$(C,A)$ & $(0,1)$ & $-t_1e^{2i\phi}$\\
$(A,A)$ & $(1,0),(0,-1),(-1,1)$ & $t_2e^{i\phi}$\\
$(B,B)$ & $(-1,0),(0,1),(1,-1)$ & $t_2e^{i\phi}$\\
$(C,C)$ & $(1,0),(0,-1),(-1,1)$ & $-t_2$
\end{tabular}
\end{ruledtabular}
\end{table}

\subsection{Band quantum geometry}\label{qgeom}
To properly capture the band geometry, we Fourier transform the directed bonds in Table~\ref{bonds} with the factor $e^{-i\mathbf k\cdot\mathbf d_{\alpha\beta}}$, where $\mathbf d_{\alpha\beta}=d_1\mathbf a_1+d_2\mathbf a_2+\mathbf r_\beta-\mathbf r_\alpha$. Including the orbital positions in this phase factor ensures that the quantum geometry reflects the physical lattice embedding, rather than an arbitrary gauge choice. For a normalized eigenvector $|u_{\mathbf k}\rangle$ of the lowest band and the projector $P=|u_{\mathbf k}\rangle\langle u_{\mathbf k}|$, the quantum geometric tensor and related quantities in Cartesian momentum coordinates are:
\begin{align*}
Q_{ij}&=\langle\partial_{k_i}u_{\mathbf k}|(1-P)|\partial_{k_j}u_{\mathbf k}\rangle,\\
g_{ij}&=\operatorname{Re}Q_{ij},\qquad \Omega=-2\operatorname{Im}Q_{xy}.
\end{align*}
We evaluate $Q_{ij}$ from matrix elements of $\partial_{k_i}H$ between the lowest band and both upper bands. The metric and curvature strictly obey the inequality constraints $\operatorname{tr}g\geq|\Omega|$ and $\det g\geq\Omega^2/4$ pointwise~\cite{Roy2014,Jackson2015Geometry,MeraOzawa2021}. With $\langle\cdot\rangle$ denoting the Brillouin-zone average and $\bar\Omega=\langle\Omega\rangle$, we introduce three dimensionless measures to quantify the deviation from the ideal Landau-level geometry:
\begin{align*}
\delta_\Omega&=\frac{\sqrt{\langle(\Omega-\bar\Omega)^2\rangle}}{|\bar\Omega|},\\
\delta_T&=\frac{\langle\operatorname{tr}g-|\Omega|\rangle}{|\bar\Omega|},\qquad
\delta_D=\frac{\langle\det g-\Omega^2/4\rangle}{\bar\Omega^2}.
\end{align*}
For an isotropic continuum lowest Landau level, $\Omega$ is constant and $g=|\Omega|\mathbf I/2$, so all three measures $\delta_\Omega, \delta_T, \delta_D$ vanish.

We scan $t_2/t\in[-0.45,0.05]$ at fixed $t_1=-t$ and $\phi=\pi/3$, refine the minima separately, and check the tabulated values on a $600\times600$ momentum mesh. All entries in Table~\ref{geomopt} correspond to a lowest band with Chern number $C=1$. Interestingly, three distinct values of $t_2$ independently minimize the bandwidth, the curvature fluctuation, and the trace deviation within this scan. The narrowest band occurs near $t_2/t=-0.13716$, with $W/t\simeq9.02\times10^{-4}$ and $\Delta_{\rm ind}/W\simeq4.70\times10^3$. The most uniform curvature is achieved near $-0.18326$, where $\delta_\Omega=0.00332$. The closest approach to the ideal isotropic metric condition occurs near $-0.12105$, where $\delta_T=2.26\times10^{-5}$ and the curvature still fluctuates by $11.7\%$.

\begin{table}[t]
\caption{\label{geomopt} Band geometry optimization. Bandwidth $W$, indirect gap $\Delta_{\rm ind}$ to the next band, curvature fluctuation $\delta_\Omega$, and trace deviation $\delta_T$ of the lowest $C=1$ band. Bold entries mark the three separate minima of $W$, $\delta_\Omega$, and $\delta_T$ in the scan.}
\begin{ruledtabular}
\setlength{\tabcolsep}{3pt}
\begin{tabular}{rrrrr}
$t_2/t$ & $W/t$ & $\Delta_{\rm ind}/t$ & $\delta_\Omega$ & $\delta_T$\\
$0$         & $0.4115$ & $3.0000$ & $0.4367$ & $0.03042$\\
$-0.250000$ & $0.3385$ & $4.5963$ & $0.10498$ & $0.02177$\\
$-0.183263$ & $0.1383$ & $4.5111$ & $\mathbf{0.003322}$ & $0.005636$\\
$-0.137158$ & $\mathbf{9.02}\times\mathbf{10}^{-4}$ & $4.2344$ & $0.08479$ & $4.30\times10^{-4}$\\
$-0.121046$ & $0.04833$ & $4.0894$ & $0.11736$ & $\mathbf{2.26}\times\mathbf{10}^{-5}$\\
\end{tabular}
\end{ruledtabular}
\end{table}

At the many-body simulation point $t_2=-t/4$, the average metric is $\langle g\rangle\simeq0.511\,\bar\Omega\,\mathbf I$, and $\Omega/\bar\Omega$ ranges from $0.790$ to $1.169$. Relative to $t_2=0$, the trace deviation falls while $\delta_D$ rises from $0.00227$ to $0.00475$. The determinant deviation $\delta_D$ is identically zero in two-band models (such as the Haldane model) because only one other band contributes to $Q_{ij}$. It therefore provides an indispensable additional diagnostic in this three-band setting. The separation of the curvature and trace minima parallels the behavior of the extended Haldane model studied in Ref.~\cite{Jackson2015Geometry}. The relation between band geometry and many-body gaps has also been studied in Chern bands without a Landau-level continuum limit~\cite{Andrews2024Geometry}.

Finally, we situate our hopping parameters within the broader context of triangular Hofstadter models. The Peierls phase around an elementary triangle is $-\pi/3$ in our orientation, equivalent to a flux of one third of a quantum through a primitive rhombus. A similar short-range triangular construction was studied by D.~Wang \textit{et al.}~\cite{DongWang2015}. At their hopping magnitude ratio $0.16$, our convention gives $t_2/t=-0.16$ and $\Delta_{\rm ind}/W\simeq63.8$, which is highly consistent with their reported ratio of $\sim 64$. However, while they studied projected single-component fermions at $\nu<1$, our model shares the hopping across all physical components and imposes a hard-core constraint at much higher fillings ($\nu=3/2$ and $4/3$).

Reversing both hopping signs selects the lowest $|C|=2$ band of the related model by Y.-F.~Wang \textit{et al.}~\cite{YifeiWang2012}. With the same physical embedding, its curvature fluctuation is $0.250$ and its indirect gap is $0.705t$, compared with $0.105$ and $4.596t$ for our lowest band at $t_2=-t/4$. Their gap-to-bandwidth ratios are comparable ($15.8$ and $13.6$, respectively). This parameter point provides the common band setting for the $N=2$ BIQH benchmark~\cite{Zeng2022} and the SU(3) and SU(4) systems, without establishing that its geometry is optimal. The many-body results refer exclusively to this parameter point.

\section{Reverse-flux trial states on the torus}\label{cf-torus}

In this appendix, we detail the continuum representation of the reverse-flux trial states and their mapping to the hard-core lattice. For the $2\times3$ torus, the lowest $C=1$ band contains $N_xN_y=6$ orbitals. The three components each contain three bosons, yielding $N_e=9$, $N_\phi=6$, and $\nu=3/2$. Defining the particle coordinates $Z_\sigma=(z^\sigma_1,z^\sigma_2,z^\sigma_3)$ and $Z=(Z_{+1},Z_0,Z_{-1})$, the unprojected reverse-flux wavefunction is:
\begin{equation}
\Psi_{\rm unproj}(Z)=
\Phi_9(Z)\prod_{\sigma=+1,0,-1}
\Phi_3(Z_\sigma)^*.
\label{torus-unprojected}
\end{equation}
Physically, the common determinant $\Phi_9$ fills nine positive-field orbitals (acting as a Jastrow factor), while each conjugate determinant fills three negative-field orbitals. Their fluxes combine to $9-3=6$ per particle, recovering the physical magnetic field. Exchanging two particles of the same component changes the sign of both relevant determinants, leaving their product symmetric. Boundary twists of the factors must combine to satisfy the desired physical boundary conditions~\cite{Pu2017}.

\subsection{Torus orbitals and LLL projection}
As an illustrative convention, we consider a rectangular torus with periods $L_x$ and $iL_y$, area $A=L_xL_y$, modulus $\tau=iL_y/L_x$, and zero boundary twists. In a Landau gauge, a normalized lowest-Landau-level (LLL) basis at positive flux $M$ is given by:
\begin{align}
\phi_j^{(M)}(z)&=\mathcal N_M e^{-y^2/(2\ell_M^2)}
\vartheta\!\begin{bmatrix}j/M\\0\end{bmatrix}
\!\left(\frac{Mz}{L_x}\middle|M\tau\right),\nonumber\\
\ell_M^2&=\frac{A}{2\pi M},
\qquad j=0,\ldots,M-1,
\label{torus-orbital}
\end{align}
where $z=x+iy$ and $\vartheta$ is the Jacobi theta function. The corresponding filled-level determinants are:
\begin{align}
\Phi_9(Z)&=\frac{1}{\sqrt{9!}}
\det_{1\leq i\leq9;\,0\leq j\leq8}
[\phi_j^{(9)}(w_i)],\nonumber\\
\Phi_3(Z_\sigma)&=\frac{1}{\sqrt{3!}}
\det_{1\leq i\leq3;\,0\leq j\leq2}
[\phi_j^{(3)}(z_i^\sigma)],
\label{torus-determinants}
\end{align}
with $(w_1,\ldots,w_9)=(Z_{+1},Z_0,Z_{-1})$. Equation~\eqref{torus-orbital} illustrates a specific gauge and geometry; however, any lattice mapping must use torus periods and boundary phases that are strictly compatible with the chosen magnetic Bloch basis.

To project Eq.~\eqref{torus-unprojected} onto the physical six-flux LLL, we define the single-particle projector kernel $K_6(z,z')=\sum_{j=0}^{5} \phi_j^{(6)}(z)\phi_j^{(6)*}(z')$. Up to an overall normalization, the projected state is:
\begin{align}
\Psi_{\rm seed}(Z)={}&
\int_{T^2}\prod_{\sigma,i}d^2z_i^{\prime\sigma}\,
\prod_{\sigma,i}
K_6(z_i^\sigma,z_i^{\prime\sigma})
\Psi_{\rm unproj}(Z').
\label{torus-projector}
\end{align}
This projection kernel preserves the torus boundary conditions. For reverse-flux states, it must be implemented in a manner strictly compatible with the physical boundary conditions~\cite{Pu2017}.

\subsection{Center-of-mass sectors}
For the proposed $\mathbf K$ matrix, $|\det\mathbf K|=2$. At $N_e/N_\phi=3/2$, the many-body center-of-mass magnetic translations along the two torus cycles satisfy:
\begin{equation}
T_x^{\rm CM}T_y^{\rm CM}
=-T_y^{\rm CM}T_x^{\rm CM}.
\label{torus-translations}
\end{equation}
After selecting a nonzero projected state in a definite $T_y^{\rm CM}$ sector, $T_x^{\rm CM}$ generates an orthogonal state with the opposite $T_y^{\rm CM}$ eigenvalue. These two states represent the topological doublet on the torus. They must be checked for the desired boundary conditions, linear independence, and normalization. Their correspondence with lattice momentum sectors depends on the torus geometry, translations, and gauge used in the orbital mapping.

\subsection{Mapping to the hard-core lattice}
Let $\{a^\dagger_{m\sigma}\}_{m=0}^{5}$ create bosons in the six physical LLL orbitals. A projected continuum state in either center-of-mass sector, indexed by $\alpha$, can be expanded in the Fock basis:
\begin{equation}
|\Psi_{\rm CF}^{(\alpha)}\rangle
=\sum_{\{n_{m\sigma}\}}C_\alpha[\{n_{m\sigma}\}]
\prod_{\sigma,m}
\frac{(a^\dagger_{m\sigma})^{n_{m\sigma}}}
{\sqrt{n_{m\sigma}!}}|0\rangle,
\label{torus-fock}
\end{equation}
where $\sum_m n_{m\sigma}=3$. Let $W_m(r)$ be six orthonormal orbitals in the lowest lattice band, with $r$ running over the 18 sites. The gauge-fixed LLL-to-Chern-band mapping replaces~\cite{Wu2013Bloch}:
\begin{equation}
a^\dagger_{m\sigma}\mapsto
d^\dagger_{m\sigma}
=\sum_{r=1}^{18}W_m(r)b^\dagger_{r\sigma}.
\label{torus-map}
\end{equation}
After applying this replacement in Eq.~\eqref{torus-fock}, we denote the resulting lattice state as $|\widetilde\Psi_{\rm CF}^{(\alpha)}\rangle$. To enforce the physical hard-core constraint, we project out states with multiple site occupancies:
\begin{equation}
|\Psi_{\rm lat}^{(\alpha)}\rangle=
\frac{\mathcal P_{\rm hc}
|\widetilde\Psi_{\rm CF}^{(\alpha)}\rangle}
{\|\mathcal P_{\rm hc}
|\widetilde\Psi_{\rm CF}^{(\alpha)}\rangle\|},
\qquad \sum_\sigma n_{r\sigma}\leq1.
\label{torus-hardcore}
\end{equation}
The two states should be checked for linear independence after projection and orthonormalized before computing the overlap matrix. We note that this hard-core projection inherently mixes different lattice bands.

Equivalently, the lattice state is a sum over occupation configurations with three particles per component and no shared sites. Before imposing momentum or SU(3) symmetry, this Fock space has a dimension of $\binom{18}{3}\binom{15}{3}\binom{12}{3}=81\,681\,600$. For a configuration with site triples $R_\sigma$ and an orbital occupation with repeated-index list $M_\sigma$, its coefficient is proportional to:
\begin{equation}
\sum_{\{n_{m\sigma}\}}C_\alpha[\{n_{m\sigma}\}]
\prod_\sigma
\frac{\operatorname{Per}W(R_\sigma,M_\sigma)}
{\sqrt{\prod_m n_{m\sigma}!}}.
\label{torus-coeff}
\end{equation}
Here, $W(R_\sigma,M_\sigma)$ is the $3\times3$ matrix of orbital amplitudes on the selected sites. Thus, the continuum projection coefficients and the gauge-fixed lattice orbitals together determine the site-basis amplitudes. The quoted subspace fidelity alone does not determine these coefficients; their reconstruction requires the explicit projected states and mapping convention.

\subsection{SU(3) numerical convention}

For the SU(3) overlap and PES comparison, the periodic $2\times3$ lattice torus has periods $2\mathbf a_1$ and $3\mathbf a_2$, with the vectors defined in Appendix~\ref{band}. The corresponding continuum modulus is
\begin{equation}
\tau=\frac32e^{i\pi/3}=\frac34+i\frac{3\sqrt3}{4}.
\label{eq:su3-tau}
\end{equation}
The ED states use zero physical boundary twists. In the continuum calculation, we write $z/(2|\mathbf a_1|)=u+\tau v$, with $u,v\in[0,1)$, and use orbitals normalized with respect to $du\,dv$:
\begin{align}
\varphi_j^{(M)}(u,v)&=(2M\,\mathrm{Im}\,\tau)^{1/4}
\sum_{n=-5}^{5}\exp\Bigl[
\frac{i\pi\tau}{M}(q_n+Mv)^2 \nonumber\\
&\qquad\qquad+2\pi i q_nu-2\pi i n\beta_M\Bigr],\nonumber\\
q_n&=j+\alpha_M+Mn,\qquad j=0,\ldots,M-1.
\label{eq:su3-orbitals}
\end{align}
In this gauge the two boundary phases are $e^{2\pi i\alpha_M}$ and $e^{2\pi i\beta_M}$, with the latter accompanied by the magnetic gauge factor $e^{-2\pi iMu}$. Before the orientation-matching conjugation discussed below, the auxiliary positive-flux orbitals use
\begin{equation}
(\alpha_M,\beta_M)=\frac{M}{6}
\left(\frac13,-\frac12\right),\qquad M=3,6,9.
\label{eq:su3-twists}
\end{equation}
The three-flux determinants in Eq.~\eqref{torus-unprojected} are complex conjugated. Thus the product has the six-flux boundary characteristics. These auxiliary continuum characteristics are chosen to match the lattice-band Wilson loops; they do not denote an inserted physical twist in the ED calculation.

For each component, the LLL projection uses the matrix elements
\begin{equation}
T_{maj}=\int_0^1\!du\,dv\,
\varphi_m^{(6)*}\varphi_a^{(3)*}\varphi_j^{(9)}.
\label{eq:su3-projection-integral}
\end{equation}
The products of these elements are contracted with the global nine-particle determinant and the three component determinants in the normalized occupation basis. The resulting coefficient tensor has dimension $56^3$, since three bosons occupy six orbitals in each component. A $64\times64$ midpoint grid was used for Eq.~\eqref{eq:su3-projection-integral}; comparison with $32\times32$ and $96\times96$ grids gives a maximum absolute elementwise difference below $5\times10^{-15}$. Increasing the image cutoff in Eq.~\eqref{eq:su3-orbitals} from five to six on the $64\times64$ grid changes these elements by less than $7\times10^{-17}$. The orbital orthonormality error is below $10^{-15}$. These checks concern the continuum projection and do not establish convergence of the many-body results with system size.

The lattice embedding is fixed independently of the ED overlap. For $k_x=0,1$ and $k_y=0,1,2$, define
\begin{align}
G^{(+)}_{j,(k_x,k_y)}
 &=\frac1{\sqrt3}\sum_{m=0}^{2}\delta_{j,k_x+2m}
 e^{-2\pi i(k_y+\beta_6)m/3},\nonumber\\
G_{j,\mathbf k}
 &=\left[G^{(+)}_{j,-\mathbf k}\right]^*,
\label{eq:su3-bloch-map}
\end{align}
where $-\mathbf k$ is taken modulo $(2,3)$. The conjugation aligns the reference orientation with that of the lattice band in the external-ket convention. Let $b_{r\mathbf k}$ be the normalized lowest-band Bloch eigenvectors in the periodic-cell convention $e^{i\mathbf k\cdot\mathbf R}$. The orbitals in Eq.~\eqref{torus-map} are
\begin{equation}
W_j(r)=\sum_{\mathbf k}b_{r\mathbf k}e^{i\gamma_{\mathbf k}}
(G^\dagger)_{\mathbf k j}.
\label{eq:su3-lattice-map}
\end{equation}
The two noncontractible momentum-space Wilson loops at the chosen base point are matched to $e^{i\pi/3}$. To accommodate the finite difference between the lattice and LLL plaquette curvatures, we use the least-norm correction to the reference link phases subject to the required plaquette differences and zero correction around those two loops. The phases $\gamma_{\mathbf k}$ then align the corrected links; the maximum correction is $1.206\times10^{-3}$ radians and the maximum residual link mismatch is below $1.4\times10^{-15}$. No many-body ED overlap enters this gauge choice.

Let $C_{\rm proj}[\{n_{m\sigma}\}]$ denote the many-body coefficients obtained from Eq.~\eqref{eq:su3-projection-integral} in the normalized occupation basis of the six-flux LLL. To match the reference orientation used in Eq.~\eqref{eq:su3-bloch-map}, we complex conjugate these coefficients in this basis,
\begin{equation*}
  C_{\rm aligned}[\{n_{m\sigma}\}]= \bigl(C_{\rm proj}[\{n_{m\sigma}\}]\bigr)^* .
\end{equation*}
We transform $C_{\rm aligned}$ to the magnetic Bloch basis and project onto the two center-of-mass momentum sectors $\mathbf K=(0,0)$ and $(1,0)$. We then map each state to the lattice, apply the onsite hard-core projection, and normalize each state separately. The squared norms immediately before this last normalization are $0.2799$ and $0.2835$. In the recorded site-basis ordering, the one-particle matrix used by the ED solver is the transpose of the external-ket matrix. Accordingly, the external trial coefficients are complex conjugated when comparing with the ED coefficients; momentum labels for the PES are correspondingly reversed. This is a convention conversion, separate from the orientation matching in Eq.~\eqref{eq:su3-bloch-map}. The recorded overlap matrix gives singular values $0.9324$ and $0.9301$, and hence $F=0.8672$.

\subsection{SU(4) numerical convention}

For the eight-particle SU(4) construction used in the overlap calculation, we use the periods $3\mathbf a_2$ and $-2\mathbf a_1$ with periodic boundary conditions, where $\mathbf a_1=(1,0)$ and $\mathbf a_2=(1/2,\sqrt3/2)$. Their ratio gives $\tau=-1/3+i/\sqrt3$. At physical flux $N_\phi=6$, the state $\mathcal P_6[\Phi_8\prod_\sigma\Phi_2^{\sigma *}]$ is obtained from the expansion of products of six- and two-flux theta orbitals in eight-flux orbitals. A nonzero center-of-mass projection and its magnetic translations generate the three trial states.

The six Landau-gauge orbitals $m=0,\ldots,5$ are converted to the $2\times3$ momentum basis by
\begin{align}
F_{(K_x,K_y),m}&=\frac{\delta_{m,K_y}+(-1)^{K_x}\delta_{m,K_y+3}}{\sqrt2},\nonumber\\
K_x&=0,1,\qquad K_y=0,1,2.
\label{eq:su4-orbital-map}
\end{align}
The continuum orbitals are sampled at the lattice sites and projected onto the corresponding lowest-band Bloch orbitals. Their phases are fixed by the nearest-neighbor Peierls phases before the onsite hard-core projection and normalization. The theta sums retain indices $r=p+6j$ with $-8\leq j\leq8$. Numerical checks give a theta-product identity residual below $8\times10^{-16}$, a maximum nearest-neighbor phase-fit error below $10^{-12}$, and a pre-hard-core trial-state Gram-matrix error below $2\times10^{-15}$. The mapped hard-core states satisfy $\|\mathcal C_2\psi\|<2\times10^{-15}$. These residuals test the stated numerical implementation and do not replace a systematic convergence analysis.


\begin{thebibliography}{99}
\bibitem{Laughlin1983} R.~B. Laughlin, {\it Anomalous Quantum Hall Effect: An Incompressible Quantum Fluid with Fractionally Charged Excitations}, \href{https://doi.org/10.1103/PhysRevLett.50.1395}{Phys. Rev. Lett. {\bf 50}, 1395 (1983)}.
\bibitem{Jain1989} J.~K. Jain, {\it Composite-fermion approach for the fractional quantum Hall effect}, \href{https://doi.org/10.1103/PhysRevLett.63.199}{Phys. Rev. Lett. {\bf 63}, 199 (1989)}.
\bibitem{Neupert2011} T. Neupert, L. Santos, C. Chamon, and C. Mudry, {\it Fractional Quantum Hall States at Zero Magnetic Field}, \href{https://doi.org/10.1103/PhysRevLett.106.236804}{Phys. Rev. Lett. {\bf 106}, 236804 (2011)}.
\bibitem{Sheng2011} D.~N. Sheng, Z.-C. Gu, K. Sun, and L. Sheng, {\it Fractional quantum Hall effect in the absence of Landau levels}, \href{https://doi.org/10.1038/ncomms1380}{Nat. Commun. {\bf 2}, 389 (2011)}.
\bibitem{RegnaultBernevig2011} N. Regnault and B.~A. Bernevig, {\it Fractional Chern Insulator}, \href{https://doi.org/10.1103/PhysRevX.1.021014}{Phys. Rev. X {\bf 1}, 021014 (2011)}.
\bibitem{Cai2023MoTe2} J. Cai, E. Anderson, C. Wang, X. Zhang, X. Liu, W. Holtzmann, Y. Zhang, F. Fan, T. Taniguchi, K. Watanabe, Y. Ran, T. Cao, L. Fu, D. Xiao, W. Yao, and X. Xu, {\it Signatures of fractional quantum anomalous Hall states in twisted MoTe$_2$}, \href{https://doi.org/10.1038/s41586-023-06289-w}{Nature {\bf 622}, 63 (2023)}.
\bibitem{Zeng2023MoTe2} Y. Zeng, Z. Xia, K. Kang, J. Zhu, P. Kn\"uppel, C. Vaswani, K. Watanabe, T. Taniguchi, K.~F. Mak, and J. Shan, {\it Thermodynamic evidence of fractional Chern insulator in moir\'e MoTe$_2$}, \href{https://doi.org/10.1038/s41586-023-06452-3}{Nature {\bf 622}, 69 (2023)}.
\bibitem{Park2023FQAH} H. Park, J. Cai, E. Anderson, Y. Zhang, J. Zhu, X. Liu, C. Wang, W. Holtzmann, C. Hu, Z. Liu, T. Taniguchi, K. Watanabe, J.-H. Chu, T. Cao, L. Fu, W. Yao, C.-Z. Chang, D. Cobden, D. Xiao, and X. Xu, {\it Observation of fractionally quantized anomalous Hall effect}, \href{https://doi.org/10.1038/s41586-023-06536-0}{Nature {\bf 622}, 74 (2023)}.
\bibitem{Lu2024FQAH} Z. Lu, T. Han, Y. Yao, A.~P. Reddy, J. Yang, J. Seo, K. Watanabe, T. Taniguchi, L. Fu, and L. Ju, {\it Fractional quantum anomalous Hall effect in multilayer graphene}, \href{https://doi.org/10.1038/s41586-023-07010-7}{Nature {\bf 626}, 759 (2024)}.
\bibitem{Halperin1983} B.~I. Halperin, {\it Theory of the quantized Hall conductance}, Helv. Phys. Acta, {\bf 56}, 75 (1983).
\bibitem{Furukawa2013} S. Furukawa and M. Ueda, {\it Integer Quantum Hall State in Two-Component Bose Gases in a Synthetic Magnetic Field}, Phys. Rev. Lett. {\bf 111}, 090401 (2013).
\bibitem{WuJain2013} Y.-H. Wu and J.~K. Jain, {\it Quantum Hall effect of two-component bosons at fractional and integral fillings}, Phys. Rev. B {\bf 87}, 245123 (2013).
\bibitem{Zeng2017} T.-S. Zeng, W. Zhu, and D. N. Sheng, {\it Two-component quantum Hall effects in topological flat bands}, Phys. Rev. B {\bf 95}, 125134 (2017).
\bibitem{Zeng2018} T.-S. Zeng and D. N. Sheng, {\it $\mathrm{SU}(N)$ fractional quantum Hall effect in topological flat bands}, Phys. Rev. B {\bf 97}, 035151 (2018).
\bibitem{Zeng2019} T.-S. Zeng, D.~N. Sheng, and W. Zhu, {\it Topological characterization of hierarchical fractional quantum Hall effects in topological flat bands with SU($N$) symmetry}, Phys. Rev. B {\bf 100}, 075106 (2019).
\bibitem{Toke2006} C. T\H{o}ke, P.~E. Lammert, V.~H. Crespi, and J.~K. Jain, {\it Fractional quantum Hall effect in graphene}, \href{https://doi.org/10.1103/PhysRevB.74.235417}{Phys. Rev. B {\bf 74}, 235417 (2006)}.
\bibitem{Toke2007SU4} C. T\H{o}ke and J.~K. Jain, {\it SU(4) composite fermions in graphene: Fractional quantum Hall states without analog in GaAs}, \href{https://doi.org/10.1103/PhysRevB.75.245440}{Phys. Rev. B {\bf 75}, 245440 (2007)}.
\bibitem{Balram2015} A.~C. Balram, C. T\H{o}ke, A. W\'ojs, and J.~K. Jain, {\it Phase diagram of fractional quantum Hall effect of composite fermions in multicomponent systems}, \href{https://doi.org/10.1103/PhysRevB.91.045109}{Phys. Rev. B {\bf 91}, 045109 (2015)}.

\bibitem{Dean2011} C.~R. Dean, A.~F. Young, P. Cadden-Zimansky, L. Wang, H. Ren, K. Watanabe, T. Taniguchi, P. Kim, J. Hone, and K.~L. Shepard, {\it Multicomponent fractional quantum Hall effect in graphene}, Nat. Phys. {\bf 7}, 693 (2011).
\bibitem{Feldman2012} B.~E. Feldman, B. Krauss, J.~H. Smet, and A. Yacoby, {\it Unconventional sequence of fractional quantum Hall states in suspended graphene}, \href{https://doi.org/10.1126/science.1224784}{Science {\bf 337}, 1196 (2012)}.
\bibitem{Liu2019} X. Liu, Z. Hao, K. Watanabe, T. Taniguchi, B.~I. Halperin, and P. Kim, {\it Interlayer fractional quantum Hall effect in a coupled graphene double layer}, Nature Phys. {\bf 15}, 893 (2019).
\bibitem{Li2019} J.~I.~A. Li, Q. Shi, Y. Zeng, K. Watanabe, T. Taniguchi, J. Hone, and C.~R. Dean, {\it Pairing states of composite fermions in double-layer graphene}, Nature Phys. {\bf 15}, 898 (2019).
\bibitem{Zhang2025Nature} N.~J. Zhang, R.~Q. Nguyen, N. Batra, X. Liu, K. Watanabe, T. Taniguchi, D.~E. Feldman, and J.~I.~A. Li, {\it Excitons in the fractional quantum Hall effect}, \href{https://doi.org/10.1038/s41586-024-08274-3}{Nature {\bf 637}, 327 (2025)}.
\bibitem{Wang2026Trilayer} C. Wang, C.~T. Tai, N. Toemtrisna, A. Gupta, L.~N. Pfeiffer, K.~W. Baldwin, and M. Shayegan, {\it Interlayer-Correlated Fractional Quantum Hall State in a Trilayer Electron System}, \href{https://doi.org/10.1103/4bpx-3mwm}{Phys. Rev. Lett. {\bf 137}, 136504 (2026)}.
\bibitem{Senthil2013} T. Senthil and M. Levin, {\it Integer Quantum Hall Effect for Bosons}, Phys. Rev. Lett. {\bf 110}, 046801 (2013).
\bibitem{Regnault2013} N. Regnault and T. Senthil, {\it Microscopic model for the boson integer quantum Hall effect}, Phys. Rev. B {\bf 88}, 161106(R) (2013).
\bibitem{Wen1992a} X.~G. Wen and A. Zee, {\it Classification of Abelian quantum Hall states and matrix formulation of topological fluids}, Phys. Rev. B {\bf 46}, 2290 (1992).
\bibitem{Wen1995} X.-G. Wen, {\it Topological orders and edge excitations in fractional quantum Hall states}, Adv. Phys. {\bf 44}, 405 (1995).
\bibitem{Zeng2024Three} T.-S. Zeng, {\it Three-component fractional quantum Hall effect in topological flat bands}, \href{https://doi.org/10.1103/PhysRevB.110.165126}{Phys. Rev. B {\bf 110}, 165126 (2024)}.
\bibitem{Hu2025PRL} X. Hu, Y. Ran, and D. Xiao, {\it Composite Fermion Theory of Fractional Chern Insulator Stability}, \href{https://doi.org/10.1103/shrz-b692}{Phys. Rev. Lett. {\bf 136}, 066504 (2026)}.
\bibitem{Hu2025PRB} X. Hu, D. Xiao, and Y. Ran, {\it Hyperdeterminants and composite fermion states in fractional Chern insulators}, \href{https://doi.org/10.1103/PhysRevB.109.245125}{Phys. Rev. B {\bf 109}, 245125 (2024)}.
\bibitem{Ding2026} P. Ding, A.~J. Millis, and Y. Zeng, {\it Composite Fermion Theory of Fractional Chern Insulators in Rhombohedral Graphene}, arXiv:2610.07174.
\bibitem{WesselTroyer2005} S. Wessel and M. Troyer, {\it Supersolid Hard-Core Bosons on the Triangular Lattice}, \href{https://doi.org/10.1103/PhysRevLett.95.127205}{Phys. Rev. Lett. {\bf 95}, 127205 (2005)}.
\bibitem{Zeng2022} T.-S. Zeng, {\it Integer quantum Hall effect of two-component hard-core bosons in a topological triangular lattice}, Phys. Rev. B {\bf 105}, 235140 (2022).
\bibitem{Roy2014} R. Roy, {\it Band geometry of fractional topological insulators}, \href{https://doi.org/10.1103/PhysRevB.90.165139}{Phys. Rev. B {\bf 90}, 165139 (2014)}.
\bibitem{ShavitOreg2024} G. Shavit and Y. Oreg, {\it Quantum Geometry and Stabilization of Fractional Chern Insulators Far from the Ideal Limit}, \href{https://doi.org/10.1103/PhysRevLett.133.156504}{Phys. Rev. Lett. {\bf 133}, 156504 (2024)}.
\bibitem{Andrews2024Geometry} B. Andrews, M. Raja, N. Mishra, M.~P. Zaletel, and R. Roy, {\it Stability of fractional Chern insulators with a non-Landau level continuum limit}, \href{https://doi.org/10.1103/PhysRevB.109.245111}{Phys. Rev. B {\bf 109}, 245111 (2024)}.
\bibitem{Sohal2018} R. Sohal, L.~H. Santos, and E. Fradkin, {\it Chern-Simons composite fermion theory of fractional Chern insulators}, \href{https://doi.org/10.1103/PhysRevB.97.125131}{Phys. Rev. B {\bf 97}, 125131 (2018)}.
\bibitem{Geraedts2017} S.~D. Geraedts, C. Repellin, C. Wang, R.~S.~K. Mong, T. Senthil, and N. Regnault, {\it Emergent particle-hole symmetry in spinful bosonic quantum Hall systems}, Phys. Rev. B {\bf 96}, 075148 (2017).
\bibitem{JainParton1989} J.~K. Jain, {\it Incompressible quantum Hall states}, \href{https://doi.org/10.1103/PhysRevB.40.8079}{Phys. Rev. B {\bf 40}, 8079(R) (1989)}.
\bibitem{Pu2017} S. Pu, Y.-H. Wu, and J.~K. Jain, {\it Composite fermions on a torus}, Phys. Rev. B {\bf 96}, 195302 (2017).
\bibitem{Wu2013Bloch} Y.-L. Wu, N. Regnault, and B.~A. Bernevig, {\it Bloch model wave functions and pseudopotentials for all fractional Chern insulators}, Phys. Rev. Lett. {\bf 110}, 106802 (2013).
\bibitem{Niu1985} Q. Niu, D.~J. Thouless, and Y.-S. Wu, {\it Quantized Hall conductance as a topological invariant}, Phys. Rev. B {\bf 31}, 3372 (1985).
\bibitem{Sheng2003} D.~N. Sheng, L. Balents, and Z. Wang, {\it Phase Diagram for Quantum Hall Bilayers at $\ensuremath{\nu}=1$}, Phys. Rev. Lett. {\bf 91}, 116802 (2003).
\bibitem{Laughlin1981} R.~B. Laughlin, {\it Quantized Hall conductivity in two dimensions}, Phys. Rev. B {\bf 23}, 5632(R) (1981).
\bibitem{Sterdyniak2011PES} A. Sterdyniak, N. Regnault, and B.~A. Bernevig, {\it Extracting Excitations from Model State Entanglement}, \href{https://doi.org/10.1103/PhysRevLett.106.100405}{Phys. Rev. Lett. {\bf 106}, 100405 (2011)}.
\bibitem{Li2008} H. Li and F.~D.~M. Haldane, {\it Entanglement Spectrum as a Generalization of Entanglement Entropy: Identification of Topological Order in Non-Abelian Fractional Quantum Hall Effect States}, Phys. Rev. Lett. {\bf 101}, 010504 (2008).
\bibitem{Sterdyniak2012RSES} A. Sterdyniak, A. Chandran, N. Regnault, B.~A. Bernevig, and P. Bonderson, {\it Real-space entanglement spectrum of quantum Hall states}, \href{https://doi.org/10.1103/PhysRevB.85.125308}{Phys. Rev. B {\bf 85}, 125308 (2012)}.
\bibitem{Pu2026} S. Pu, L. Peng, and S. Adam, {\it Composite fermions in ideal Chern bands}, \href{https://doi.org/10.48550/arXiv.2610.01217}{arXiv:2610.01217}.
\bibitem{Jolicoeur2007Negative} Th. Jolicoeur, {\it Non-Abelian states with negative flux: A new series of quantum Hall states}, Phys. Rev. Lett. \textbf{99}, 036805 (2007).
\bibitem{Moller2008Pair} G.~M\"oller, S.~H. Simon, and E.~H. Rezayi, {\it Paired composite fermion phase of quantum Hall bilayers at $\nu=1/2+1/2$}, Phys. Rev. Lett. \textbf{101}, 176803 (2008).
\bibitem{Shi2026} Z.~D. Shi and T. Senthil, {\it Superconductivity and non-Fermi liquid metals in a charge-1/3 anyon fluid}, 	\href{https://doi.org/10.48550/arXiv.2606.20403}{arXiv:2606.20403}.
    
\bibitem{Jackson2015Geometry} T.~S. Jackson, G. M\"oller, and R. Roy, {\it Geometric stability of topological lattice phases}, \href{https://doi.org/10.1038/ncomms9629}{Nat. Commun. {\bf 6}, 8629 (2015)}.
\bibitem{MeraOzawa2021} B. Mera and T. Ozawa, {\it K\"ahler geometry and Chern insulators: Relations between topology and the quantum metric}, \href{https://doi.org/10.1103/PhysRevB.104.045104}{Phys. Rev. B {\bf 104}, 045104 (2021)}.
\bibitem{DongWang2015} D. Wang, Z. Liu, W.-M. Liu, J.-P. Cao, and H. Fan, {\it Fermionic non-Abelian fractional Chern insulators from dipolar interactions}, \href{https://doi.org/10.1103/PhysRevB.91.125138}{Phys. Rev. B {\bf 91}, 125138 (2015)}.
\bibitem{YifeiWang2012} Y.-F. Wang, H. Yao, C.-D. Gong, and D.~N. Sheng, {\it Fractional quantum Hall effect in topological flat bands with Chern number two}, \href{https://doi.org/10.1103/PhysRevB.86.201101}{Phys. Rev. B {\bf 86}, 201101(R) (2012)}.
\end{thebibliography}
\end{document}